\documentclass[conference, compsoc]{IEEEtran}

\usepackage{amsmath,amssymb,amsfonts}
\usepackage{booktabs}
\usepackage{array}
\usepackage{graphicx}
\usepackage{xspace}
\usepackage{xcolor}
\usepackage{microtype}
\usepackage{listings}
\usepackage{tikz}
\usetikzlibrary{positioning,arrows.meta,calc}
\usepackage{algorithm}
\usepackage{algpseudocode}
\algrenewcommand{\algorithmicrequire}{\textbf{Input:}}
\algrenewcommand{\algorithmicensure}{\textbf{Output:}}
\usepackage{cite}
\usepackage[hyphens]{url}
\usepackage[hidelinks]{hyperref}   % load late
\usepackage[capitalise,noabbrev]{cleveref}  % load after hyperref
\usepackage{tabularx,array,booktabs}

\newcommand{\sys}{\textsc{CapLift}\xspace}

\newcommand{\takeaway}[2]{%
    \par\medskip
    \noindent\begin{tikzpicture}
        \node[draw=black, fill=black!3, rounded corners=3pt,
              line width=\fboxrule, inner xsep=6pt, inner ysep=5pt,
              outer sep=0pt, align=justify,
              text width=\dimexpr\linewidth-12pt-2\fboxrule\relax]
            {\textbf{Takeaway #1.} #2};
    \end{tikzpicture}%
    \par\medskip
}

\begin{document}
\bstctlcite{caplift_bib_control}

\title{Breaking the Harness Ceiling: Formalizing Crash Capabilities with API Recomposition}

\author{
  \IEEEauthorblockN{%
    \href{mailto:1342011793@stu.xjtu.edu.cn}{Zian Luo}\IEEEauthorrefmark{1},
    \href{mailto:yunlong.lyu97@gmail.com}{Yunlong Lyu}\IEEEauthorrefmark{2},
    \href{mailto:norrrliu@gmail.com}{Yinuo Liu}\IEEEauthorrefmark{2},
    \href{mailto:yangliu@xjtu.edu.cn}{Yang Liu}\IEEEauthorrefmark{1},
    \href{mailto:jrli@sc.ecnu.edu.cn}{Juanru Li}\IEEEauthorrefmark{3},
    \href{mailto:spinpx@gmail.com}{Peng Chen}\IEEEauthorrefmark{4},
    \href{mailto:tingliu@mail.xjtu.edu.cn}{Ting Liu}\IEEEauthorrefmark{1},
    \href{mailto:chenho@hku.hk}{Hao Chen}\IEEEauthorrefmark{2}}
  \IEEEauthorblockA{\IEEEauthorrefmark{1}Xi'an Jiaotong University}
  \IEEEauthorblockA{\IEEEauthorrefmark{2}The University of Hong Kong}
  \IEEEauthorblockA{\IEEEauthorrefmark{3}East China Normal University}
  \IEEEauthorblockA{\IEEEauthorrefmark{4}Independent Researcher}
}

\maketitle

\begin{abstract}
Fuzzing is an effective method for finding memory safety bugs, but determining their security impacts from crashes remains challenging.
Existing approaches assess crash capabilities by varying inputs within a fixed fuzzing harness.
However, input variation cannot reveal security consequences that require API calls the harness never invokes.
In C/C++ libraries, such calls can change which objects and data a faulty memory access reaches or how the accessed data is subsequently used.

We present \sys{}, a framework for assessing memory corruption bugs that breaks this harness ceiling through capability formalization and API recomposition.
We formalize crash capabilities using an eight-attribute profile that relates the target memory access to its observed effects under a given API usage.
This formulation turns capability assessment into a search for API sequences and inputs that satisfy specified access and effect conditions.
To construct these sequences, \sys{} composes API calls using the dependencies, state updates, and data-flow relations recovered by path-sensitive analysis.
For each resulting sequence, \sys{} generates a harness and combines constraint solving with execution feedback to find inputs that satisfy these conditions.
Our evaluation on CVE-reported vulnerabilities in real-world libraries shows that \sys{} uncovers crash capabilities beyond the reach of the original harnesses.
\end{abstract}

\section{Introduction}
\label{sec:intro}

Fuzzing is an effective and widely used technique for finding memory safety bugs in software~\cite{ossfuzz_study}. Google's OSS-Fuzz provides continuous fuzzing infrastructure for open-source projects. By July 2026, it had found and reported tens of thousands of bugs across the open-source ecosystem~\cite{ossfuzz_codemender2026}. Its crash reports give maintainers inputs that reproduce detected faults, together with diagnostics from tools such as AddressSanitizer (ASan)~\cite{ossfuzz_study,asan}. However, turning these findings into security consequences requires understanding which bugs pose the actual risk and prioritizing their fixes, yet a reported crash may reveal limited aspects of a bug's security impact~\cite{evocatio}. When that impact is underestimated, potentially exploitable bugs may be treated as ordinary crashes and receive insufficient attention among accumulating reports, delaying their fixes~\cite{syzscope,attacker_control}. If a fix is delayed beyond OSS-Fuzz's disclosure deadline, the report can become public while the bug remains unpatched~\cite{ossfuzz_disclosure}. Attackers can then use the reports to investigate and exploit bugs whose severity maintainers have not recognized. Maintainers therefore need crash assessment that reveals the security consequences of reported bugs and supports timely prioritization.

However, existing work primarily assesses reported crashes by exploring alternative inputs to the program that produced them~\cite{evocatio,sleuth,attacker_control}. For a library tested by OSS-Fuzz, this program includes a \emph{fuzzing harness} that passes input values and buffers to the library's application programming interfaces (APIs)~\cite{ossfuzz_setup}. Early work on crash assessment, such as Evocatio~\cite{evocatio}, guides input mutation using observed access sizes, offsets, and affected objects. Subsequently, Sleuth~\cite{sleuth} explores execution paths to find additional error types and locations. More recently, Attacker Control~\cite{attacker_control} uses symbolic constraints to estimate which access addresses, sizes, and written values an attacker can choose, revealing the potentials of formal methods for crash assessment. These methods reveal effects beyond the reported crash, but their search remains within the API uses supported by the harness that produced it. This boundary matters because API calls prepare the objects and data that a faulty memory access reaches and determine how the accessed data is subsequently used. Calls absent from the harness may place sensitive data within reach of the access or expose the data it reads. Consequently, even when these assessment methods are applied to OSS-Fuzz reports, they can miss security consequences that can be composed by valid API calls made by real applications but absent from the existing harness used to discover the bug.

\begin{figure}[t]
    \centering
    \includegraphics[width=\linewidth]{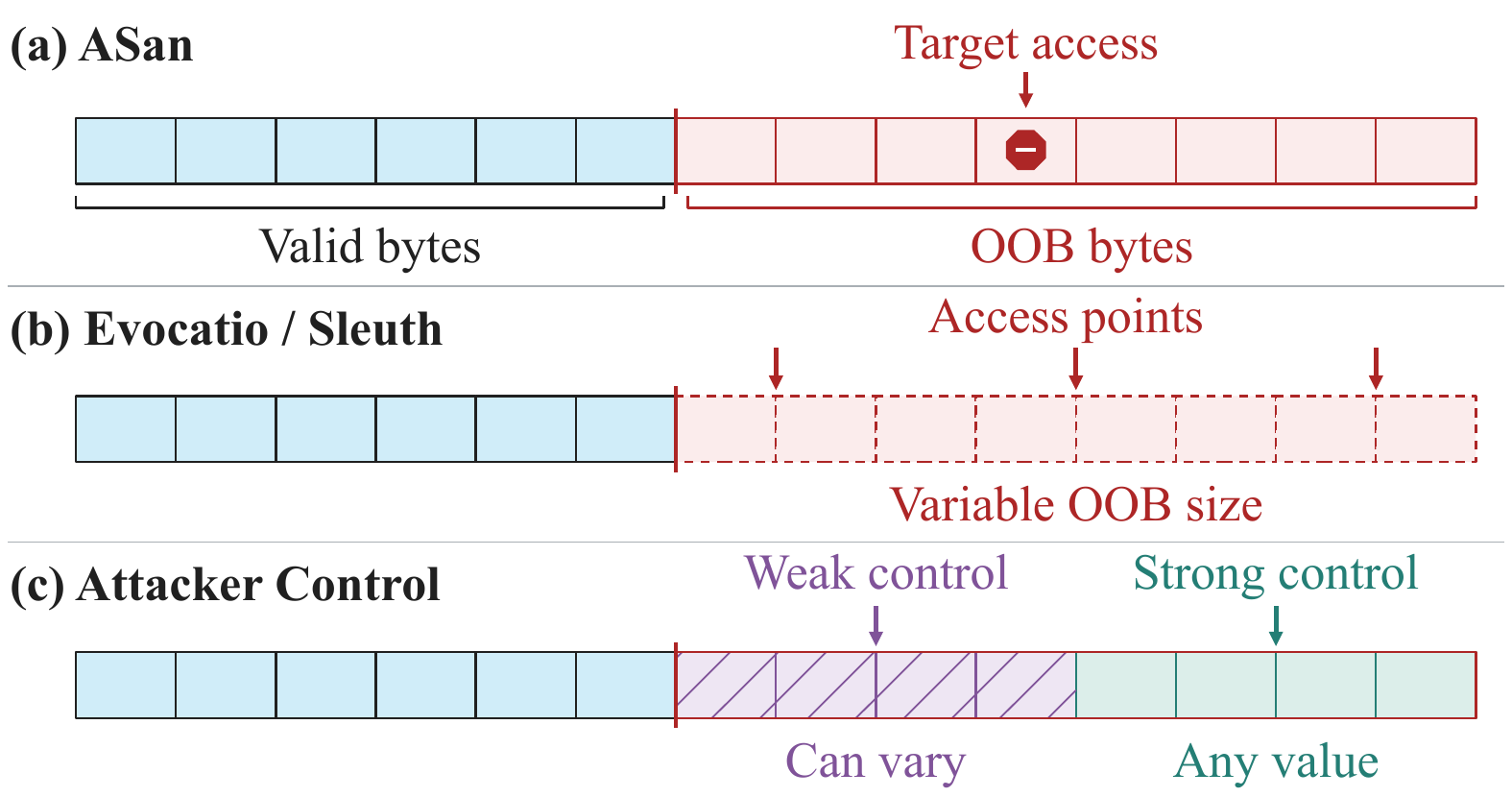}
    \caption{Assessment views within the original harness. Control is illustrated for values written to the OOB region.}
    \label{fig:intro_case}
\end{figure}

\autoref{fig:intro_case} summarizes the information these methods provide for an out-of-bounds (OOB) crash. ASan reports a single invalid access and stops execution. Evocatio and Sleuth explore inputs that reveal different access positions and extents, as illustrated by the arrows and dashed cells in \autoref{fig:intro_case}(b). Attacker Control characterizes the values an attacker can induce for access inputs. For the OOB-write values illustrated in \autoref{fig:intro_case}(c), weak control means that the attacker can vary a value, whereas strong control permits every value in its domain. These views help assess the faulty access, but remain bounded by the objects and operations available in the harness. They cannot expose effects that require additional API calls to prepare a different object at the OOB addresses or use the accessed data afterward. This shared boundary is the \emph{harness ceiling}.

\begin{figure}[t]
    \centering
    \includegraphics[width=\linewidth]{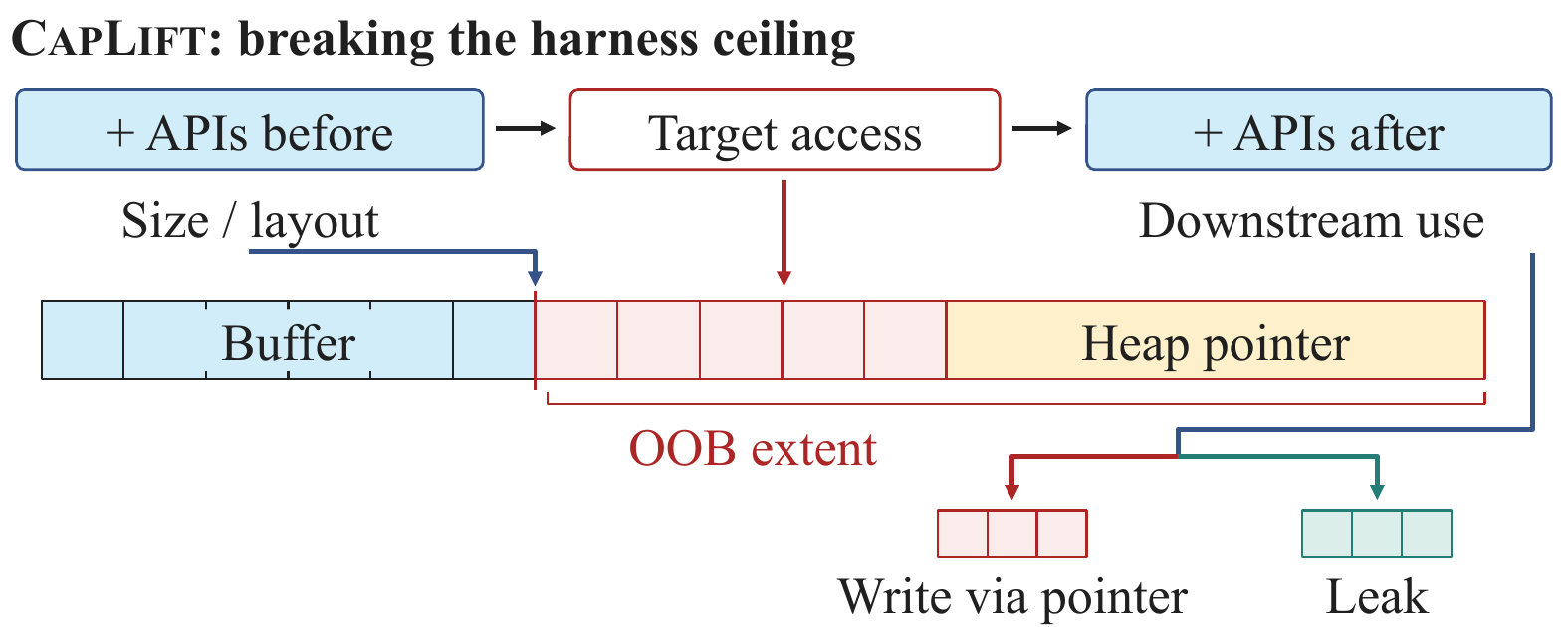}
    \caption{API recomposition expands assessment through object preparation before the target access and data use afterward.}
    \label{fig:intro_caplift}
\end{figure}

\autoref{fig:intro_caplift} illustrates how \sys{} breaks this ceiling by composing API calls before and after the target access. Earlier calls can change buffer sizes, allocation lifetimes, and memory layout, altering both the OOB extent and the objects within reach. Later calls can disclose data obtained by an OOB read or use an affected pointer in a subsequent memory operation. A heap pointer reached by the OOB access, for example, may be disclosed to the caller or used as the destination of a later write, depending on the access and the subsequent API calls. Assessment must therefore connect object preparation, the target access, and downstream data use in the same execution. Reconstructing these connections provides evidence of security consequences under library uses that the original harness does not exercise.

Turning this broader assessment into an automated analysis presents three challenges. First, the same OOB access range can have different security consequences depending on the objects and data it reaches and how the accessed data is used. Defining a capability therefore requires connecting the access to these objects and the downstream effects through formulations that can guide a search for API compositions. Second, identifying suitable API calls requires understanding which calls can prepare the required objects or use the accessed data, and under what execution paths, arguments, and object states they do so. Composing them requires satisfying initialization, argument, and lifetime dependencies across calls~\cite{apicraft} while preserving the target OOB access. Third, changing an input can alter both the access range and the allocation sizes and memory layout, which affect the downstream effects. Finding a suitable input therefore requires satisfying the access, state, and layout constraints together. Assessment must then verify that the target OOB access produces the required effect in the same execution.

\sys{} addresses these challenges through capability formalization, API recomposition, and input solving with execution feedback. We define assessment goals as conditions on the objects reached by the target access, the values written, or the subsequent uses of read data. A capability profile links each observed access to these objects, values, and effects, providing evidence for checking a goal. Starting from the reported crash and harness, \sys{} analyzes relevant API paths and summarizes their required state, state changes, and data flow. These summaries guide the selection and ordering of calls that prepare memory or use read results while satisfying dependencies between calls. For each selected sequence, \sys{} generates a runnable harness and solves for inputs that satisfy the path conditions and assessment goal. It then executes the harness to check the target access and required effects, using the measured memory layout to refine the constraints when the access misses the selected region. A capability is confirmed when the API requirements, target access, and goal conditions all hold in the same execution. The resulting profile, harness, and input provide reproducible evidence of that capability.

\section{Background and Motivating Example}
\label{sec:motivation}

\subsection{Crash Capabilities}
\label{subsec:background_concepts}

In this paper, a \emph{crash capability} describes what a reported memory-safety bug can read or modify and how the program uses the accessed data under particular inputs and API calls. We focus on OOB reads and writes. Assessing these capabilities requires identifying the access range and repetition, the objects and values involved, and the resulting effects. These observations connect an invalid access to concrete evidence of the bug's security impact.

\noindent\textbf{Read capabilities.} An OOB read may obtain another object's contents, including buffer data or pointer fields. The accessed range and the object's identity establish what data the bug can reach. A caller-visible disclosure is established when data obtained out of bounds reaches an API return or other output~\cite{kleak}. This can expose sensitive contents or information about memory layout. If the program uses a value obtained by the read as an address, it may also affect a subsequent memory operation. The security consequence therefore depends on both the data obtained and its subsequent use.

\noindent\textbf{Write capabilities.} An OOB write can modify another object's contents or fields. Its impact depends on which object is affected, whether the object is still live, and how the program uses the modified field~\cite{alphaexp2023}. Assessment must also characterize the written values and their dependence on input~\cite{attacker_control}. Writing a fixed value and supplying bytes through input provide different forms of control. For example, overwriting a live object's pointer field with input-derived bytes establishes a corruption capability that may affect later memory operations. Assessment therefore should determine which write addresses and values can be influenced through the input.

\noindent\textbf{Assessment and evidence.} These capabilities provide evidence for prioritizing fixes and investigating exploitability~\cite{evocatio,attacker_control}. Each demonstrated capability should be supported by an execution that connects the faulty access to the claimed effect under recorded input and API conditions. This evidence explains how the effect arises and supports its reproduction. \autoref{sec:formulation} makes these requirements precise through two concepts. An \emph{assessment goal} specifies the effect to search for, while a \emph{capability profile} records the access, objects, values, and effects observed during an execution.

\subsection{Motivating Example}
\label{subsec:libaom_example}

\begin{figure}[t]
    \centering
    \includegraphics[width=\columnwidth]{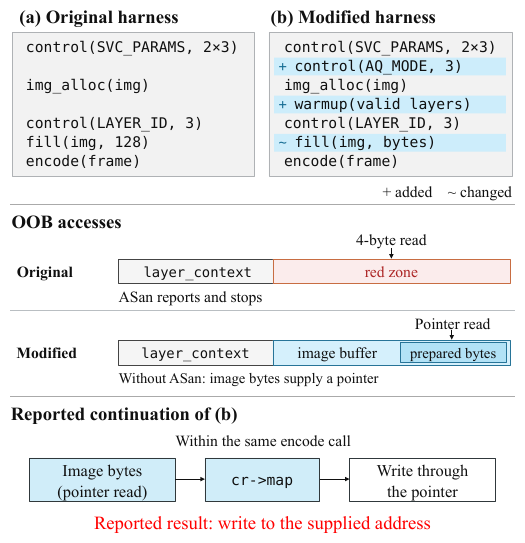}
    \caption{Harness changes expose a pointer-based write beyond the initial OOB-read report in \texttt{libaom}~\cite{cve_oobread,cve_oobwrite}.
    API calls and memory layout are simplified.}
    \label{fig:motivation}
\end{figure}

\autoref{fig:motivation} contrasts two different consequences, from an OOB read to an arbitrary address write, of the same OOB crash in \texttt{libaom}, an AV1 codec library used in Chrome~\cite{cve_oobread,cve_oobwrite}. In the original harness, \texttt{SVC\_PARAMS} creates an array of records that store the encoder's state. The caller selects which state to use through \texttt{LAYER\_ID}. Although the configuration permits only IDs 0 and 1, the library accepts ID 3 without checking its validity. The subsequent \texttt{encode} call uses this invalid ID to locate the corresponding state and reads beyond the array. ASan reports a 4-byte OOB read and stops execution.

\noindent\textbf{Preparing state and data.} The modified harness in \autoref{fig:motivation}(b) prepares encoder state and image contents for the write. The \texttt{AQ\_MODE} call enables cyclic refresh, which updates a buffer through \texttt{cr->map}. Calls to \texttt{encode} with valid layer IDs prepare the per-layer state and are grouped as \texttt{warmup} in the figure. The harness then selects invalid ID 3, fills the image with bytes representing the intended write address, and calls \texttt{encode} again.

\noindent\textbf{From an OOB read to a write.} In the reported memory layout, the invalid layer ID causes the encoder to read a map pointer from an address inside the image buffer. The prepared image bytes are therefore interpreted as a pointer and installed in \texttt{cr->map}. Cyclic refresh then writes through that pointer during the same \texttt{encode} call. The reported execution writes \texttt{0x00} or \texttt{0x01}, starting at an address supplied through the image bytes~\cite{cve_oobwrite}. The API changes prepare the state and pointer data used by the write. Running without ASan allows execution to continue past the prerequisite OOB read so that this effect can be observed.

\noindent\textbf{Implications for assessment.} The pointer read supplying \texttt{cr->map} is distinct from the original 4-byte read. These reports therefore establish additional capabilities of the same bug through different API uses. The formalization in \autoref{sec:formulation} assesses a specific target access and requires evidence linking that operation to its claimed effect. For the write described here, the relevant connection is from the OOB pointer read to the later store. The example motivates assessing how API calls prepare memory and how the program subsequently uses the accessed data.

\section{Formalizing Crash Capabilities}
\label{sec:formulation}

We assess a reported OOB access by searching for API calls and inputs that make it produce a specified effect. The \emph{target access} identifies the memory operation under assessment, while an \emph{assessment goal} states the required effect. We first define the execution context, then construct a \emph{capability profile} linking the access to its objects, data, and effects, and finally state the conditions for a successful assessment.

\subsection{Target Access and Execution Context}
\label{subsec:chain_and_harness}
\label{subsec:2d_space}

The target memory operation remains fixed while we vary the surrounding API calls and input. Let $H_0$ be the original harness and $x_0$ the input that triggers the reported OOB access. The read or write operation at the reported source location is the target access. A candidate harness $H$ calls functions from the library's public API set $\mathcal A$, and its input $x$ supplies arguments and buffer contents. The input can also determine which calls execute and how many times they repeat.

To establish what a candidate demonstrates, we observe its execution trace $\tau=\tau(H,x;\rho)$, where $\rho$ records compilation, instrumentation, and runtime settings. These settings include whether ASan is enabled, which can affect whether later effects are observed. The trace records the API calls, memory accesses, and data uses needed to connect the target access to its effects.

API calls determine how objects are prepared and how accessed data is used. We write their order in the trace as $\pi(\tau)=\langle c_1,\ldots,c_k,\ldots,c_L\rangle$, where $L$ is the number of calls and $c_j$ records the $j$-th call's API, arguments, and objects. For a target access occurring during $c_k$, earlier calls may prepare the objects and data it reaches. Subsequent uses can occur within the remainder of $c_k$ or in later API calls.

\subsection{Capability Profiles}
\label{subsec:8d_metric}

\begin{figure}[t]
    \centering
    \includegraphics[width=\columnwidth]{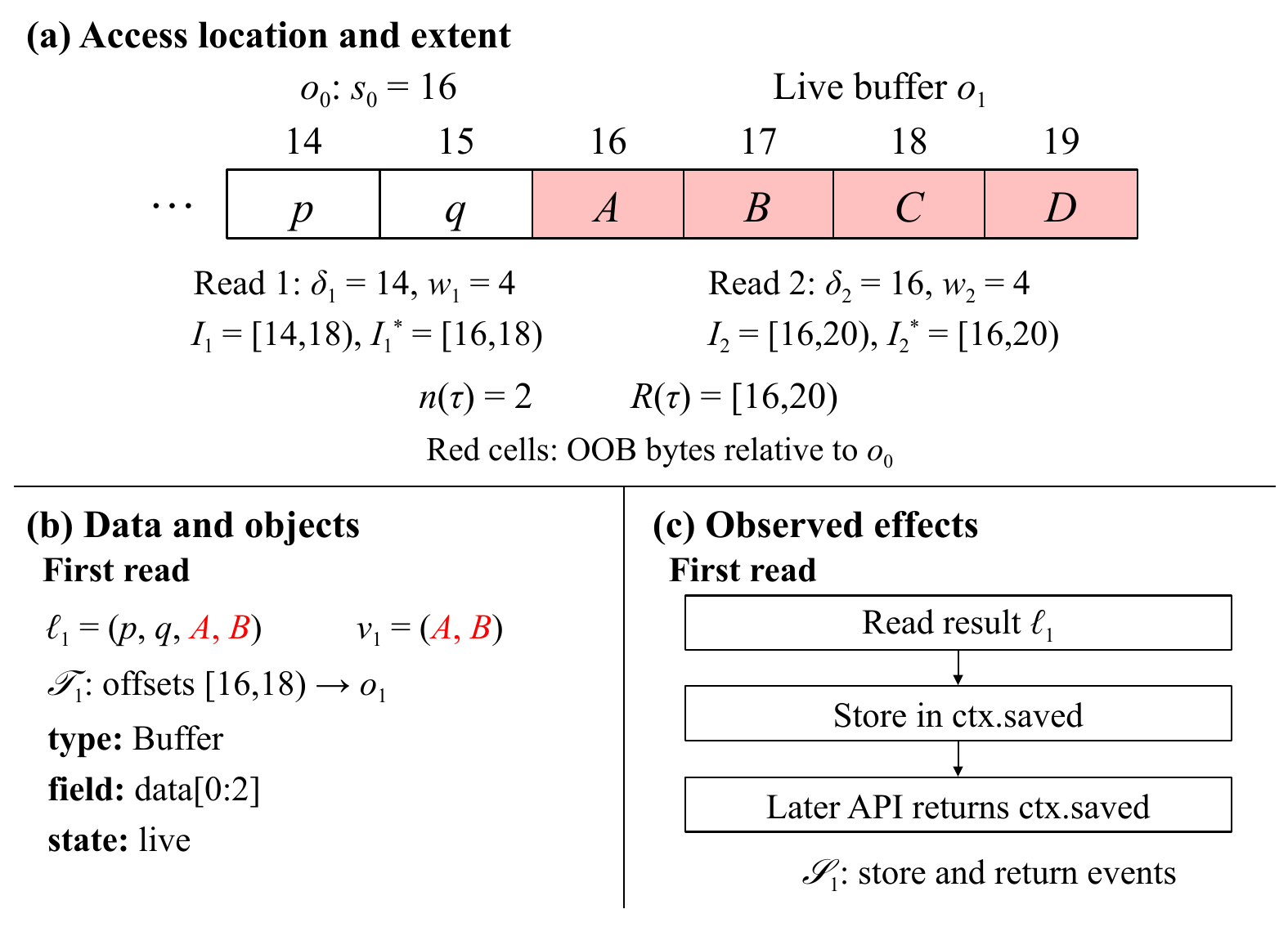}
    \caption{Two occurrences of the target OOB read during one allocation lifetime. The profile connects (a) access ranges, (b) the first read's data and source object, and (c) its stored and returned result.}
    \label{fig:capability-example}
\end{figure}

A capability profile records the evidence from one execution needed to check an assessment goal. We organize this evidence into access ranges and repetition, accessed objects and values, and observed effects. \autoref{fig:capability-example} follows two OOB occurrences of the same read operation. Our running goal is to show that the first read obtains data from a neighboring live buffer and that a later API call returns this data to the caller.

\noindent\textbf{Locating the OOB bytes.} An access can cross an allocation boundary and include both valid and OOB bytes. We separate these portions relative to the intended allocation $o_0$, whose base address is $b_0$ and size is $s_0>0$ bytes. Each profile groups target OOB events associated with one allocation instance during its lifetime in $\tau$. Index $i$ numbers these memory-access events, whereas $j$ above numbers API calls. For event $i$, let $a_i$ be the starting address and $w_i>0$ the access width. We compute its offset $\delta_i$, full byte range $I_i$, and OOB portion $I_i^{\ast}$ as
\begin{equation}
\begin{aligned}
    \delta_i &= a_i-b_0, \\
    I_i &= [\delta_i,\delta_i+w_i), \\
    I_i^{\ast} &= I_i\setminus[0,s_0).
\end{aligned}
\end{equation}

Intervals contain integer byte offsets. In \autoref{fig:capability-example}(a), the allocation has $s_0=16$ bytes, and the first read starts at offset $14$ with width $4$. Its full range is $I_1=[14,18)$, but only $I_1^{\ast}=[16,18)$ lies outside the allocation. The read therefore obtains two OOB bytes.

\noindent\textbf{Repetition and coverage.} Repeated accesses may revisit the same bytes, so we distinguish the number of OOB events from their combined coverage. Let $n(\tau)$ count the target OOB events associated with $o_0$ during its lifetime. The union
\begin{equation}
    R(\tau)=\bigcup_{i=1}^{n(\tau)}I_i^{\ast}
\end{equation}
records the distinct OOB byte offsets reached by those events. In the example, the second read reaches $I_2^{\ast}=[16,20)$. Thus, $n(\tau)=2$ and $R(\tau)=[16,20)$, covering four distinct OOB bytes despite the overlap between the reads.

\noindent\textbf{Objects and values.} To check whether the read obtains data from the neighboring buffer, we identify what occupies the OOB addresses. For event $i$, $v_i$ records the bytes read from or actually written to $I_i^{\ast}$. The mapping $\mathcal T_i$ associates address intervals within $b_0+I_i^{\ast}$ with objects and fields, including each object's type and lifetime state at the access. An interval whose object cannot be identified is marked as unknown. We retain these mappings as $\mathcal T(\tau)=\langle(i,\mathcal T_i)\rangle_{i=1}^{n(\tau)}$. In \autoref{fig:capability-example}(b), the first read obtains bytes $A$ and $B$ from the OOB interval $I_1^{\ast}$, so $v_1=(A,B)$. The mapping $\mathcal T_1$ identifies the neighboring live buffer's data field as the source of these bytes.

\noindent\textbf{Read effects.} Establishing disclosure also requires showing that the OOB data reaches an output. The program uses the complete read result $\ell_i$, which can contain both valid and OOB bytes. In the example, $\ell_1=(p,q,A,B)$, while $v_1=(A,B)$ contains only the OOB bytes. We record uses of $\ell_i$ and values computed from it in $\mathcal S_i$, including field stores, memory operations, API returns, and outputs in the remainder of $\tau$. Each event records its originating read index $i$, operation, associated values or memory locations, and position in the trace. If no use is observed, $\mathcal S_i=\varnothing$.

In \autoref{fig:capability-example}(c), $\mathcal S_1$ records the store of $\ell_1$ into \texttt{ctx.saved} and the subsequent return of that field. This establishes that the OOB bytes $A$ and $B$ reach the caller. A disclosure goal requires this data-flow connection from the OOB portion to the output. An output using only the valid bytes $p$ and $q$ would not satisfy that goal, even though it uses part of $\ell_1$.

\noindent\textbf{Write effects.} For an OOB write, we establish which OOB bytes were actually written. Here, $\mathcal S_i$ records the completed store's destination interval, objects or fields, and previous and stored byte values, together with the target-write index $i$ and its position in $\tau$. These records support checking the destination and value required by a write goal.

For either direction, we collect effects as $\mathcal S(\tau)=\langle(i,\mathcal S_i)\rangle_{i=1}^{n(\tau)}$. The access index links these effects to the corresponding ranges, values, and objects. Together, the eight attributes form the capability profile
\begin{equation}
\begin{aligned}
\mathcal M(\tau)=\bigl(&s_0,\langle\delta_i\rangle_i,
    \langle(w_i,I_i^{\ast})\rangle_i,\langle v_i\rangle_i,\\
    &n(\tau),R(\tau),\mathcal T(\tau),\mathcal S(\tau)\bigr),
\end{aligned}
\end{equation}
where each sequence ranges over $i=1,\ldots,n(\tau)$. The profile preserves the connection between each target access event and its observed effects.

\subsection{Assessment Goals and Search Objective}
\label{subsec:aggregation}
\label{subsec:scope_rules}

An assessment goal specifies what we want an execution to establish, while a profile records what occurred. For the fixed target access, a goal $g$ states conditions on the accessed region, written bytes, or uses of read data. We write $\tau\models g$ when the execution contains the target OOB access and satisfies all of the goal's conditions under the recorded settings $\rho$.

For our running goal, $I_1^{\ast}$ and $\mathcal T_1$ establish that the first read obtains bytes from the neighboring live buffer, and $v_1$ records those bytes as $(A,B)$. The events in $\mathcal S_1$ connect these bytes to the later API return. Together, these observations establish the required data source and caller-visible effect in the same execution.

We search for a harness and input that both satisfy the library's API requirements and realize the goal. Let $\operatorname{Valid}_{\rho}(H,x)$ mean that $H$ compiles against the public interface and the recorded calls meet the library's API requirements, including those on argument bindings, object initialization, and lifetimes. The assessment problem is
\begin{equation}
\begin{aligned}
    \text{find } &(H,x)\quad\text{such that}\\
    &\operatorname{Valid}_{\rho}(H,x)
    \land \bigl(\tau(H,x;\rho)\models g\bigr).
\end{aligned}
\end{equation}

A satisfying execution demonstrates the specified capability. When all profile attributes are measurable, we return $(H,x,\rho,\mathcal M(\tau))$ so that the harness, input, and execution conditions accompany the recorded evidence. We compare the confirmed capabilities with those observed under $H_0$ to identify additional capabilities. \autoref{sec:design} describes how we construct candidates, solve for inputs, and validate their executions.

\providecommand{\algorithmautorefname}{Algorithm}
\section{Design}
\label{sec:design}

\begin{figure*}[t]
    \centering
    \includegraphics[width=\textwidth]{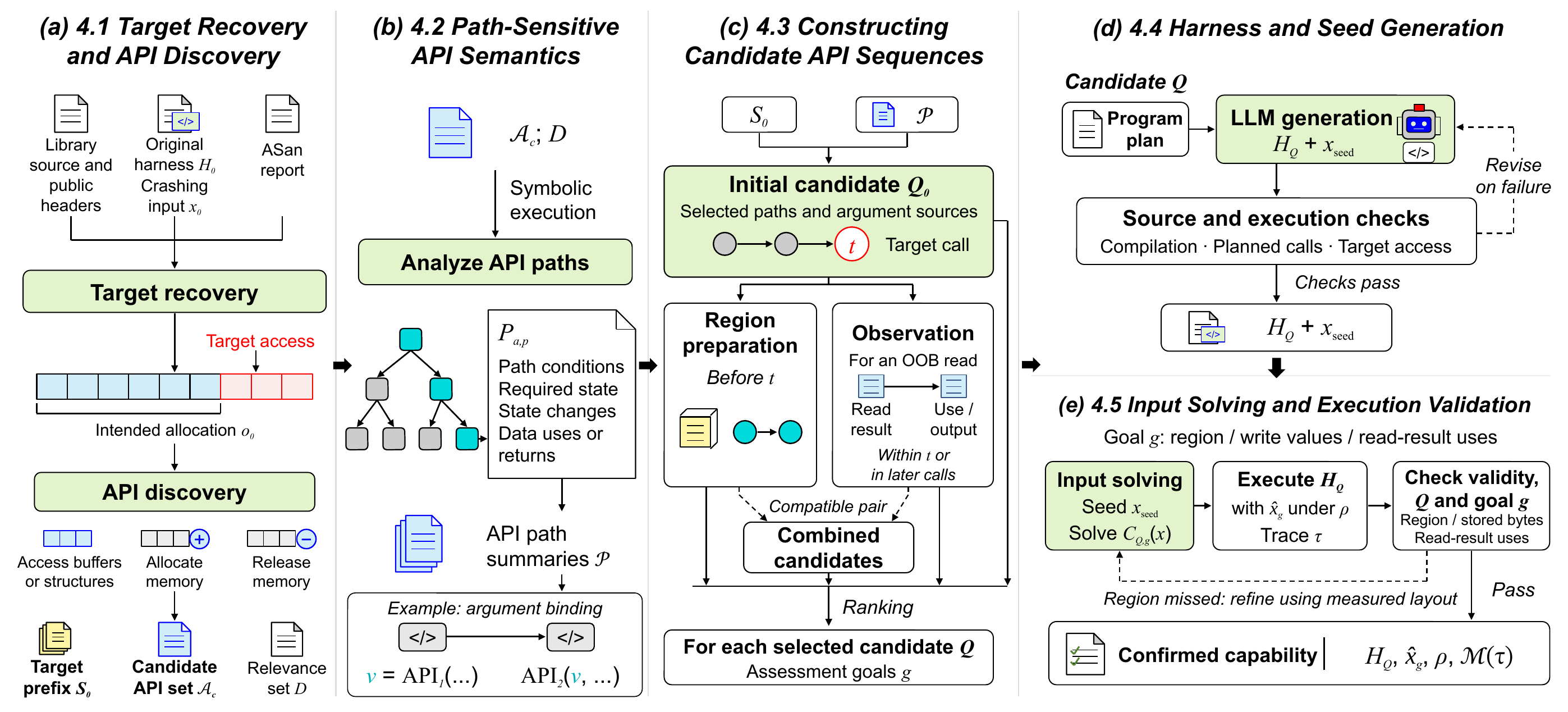}
    \caption{Overview of \sys{}.
    \sys{} uses API path summaries to construct candidate API sequences that prepare memory regions or observe the target-read result.
    It generates and checks harnesses for selected sequences, then solves for inputs and validates executions to confirm crash capabilities.}
    \label{fig:design_overview}
\end{figure*}

\sys{} searches for a harness and input that realize an assessment goal for a fixed target access, as formulated in \autoref{subsec:scope_rules}. \autoref{fig:design_overview} shows how the five phases divide this search. We first connect the reported access to relevant objects and public APIs, then summarize the requirements and effects of their execution paths. These relations support candidate API sequences that prepare objects or use the accessed data. Each selected candidate specifies an intended effect to assess and is implemented as a runnable harness. We then solve for inputs and validate the resulting executions. Path summaries guide this search, while the capability profile records the execution evidence used to confirm a goal.

\subsection{Target Recovery and API Discovery}
\label{subsec:design_recovery}

API recomposition requires both public APIs that can affect the target and a starting sequence that supplies its prerequisites. This phase identifies relevant APIs through the objects involved in the reported access and recovers the original calls that prepare the required objects and values. Its inputs are the library source and public headers, original harness $H_0$, crashing input $x_0$, and ASan report.

\noindent\textbf{Recovering target objects.} We locate the target access using the report's source location and call stack, then execute $H_0$ on $x_0$ with instrumentation to identify the intended allocation $o_0$. The execution records the access's base pointer and address, together with allocation addresses, sizes, and lifetimes. Using these records and the source's structure definitions, we identify fields that point to $o_0$ and trace their containing structures back to public API arguments in $H_0$. The recovered types and fields provide search criteria for other APIs that may access these objects or their data.

\noindent\textbf{Discovering relevant APIs.} Using the recovered buffer and structure types, we inspect public APIs and the functions they call. APIs that use these types in their parameters, return values, or field accesses form $\mathcal A_{\mathrm{type}}$. They may change the state used by the target access or use the accessed data. We also seek APIs that can change which objects occupy the OOB addresses and whether those objects remain live. To find them, we locate allocation and release operations in the source and trace their callers to public APIs, forming $\mathcal A_{\mathrm{alloc}}$ and $\mathcal A_{\mathrm{free}}$. The candidate API set is
\begin{equation}
    \mathcal A_c =
    \mathcal A_{\mathrm{type}}
    \cup \mathcal A_{\mathrm{alloc}}
    \cup \mathcal A_{\mathrm{free}}.
\label{eq:candidate_api_set}
\end{equation}

\noindent\textbf{Recovering the target prefix.} Composing new calls also requires a starting sequence that retains the preparation needed to reach the target access. We trace the definitions of its base pointer, index, access size, and other required values to recover the original calls that create the relevant objects or update these values. We keep those calls in their original order to form the \emph{target prefix} $S_0$, ending with the target call $t$ that triggers the access.

The next phase analyzes $\mathcal A_c$ using the recovered object and access dependencies. Candidate construction in \autoref{subsec:design_sequences} uses $S_0$ as the starting sequence to extend with selected APIs.

\subsection{Path-Sensitive API Summaries}
\label{subsec:design_api_effects}

An API's requirements and effects depend on the path taken through it. To compose calls, we need to know what state each path requires and what values or objects it provides to subsequent calls. We therefore analyze relevant paths separately and summarize these relations. The summaries guide both the choice of additional calls and the constraints used to find inputs for them.

The \emph{relevance set} $D$ identifies the objects and values from which we trace relevant operations. It contains the recovered buffer regions, referring fields, and expressions for the access base, index, size, and other required values. For a read, $D$ also includes the target-read result so that we can follow how the API stores, uses, or returns the data it reads.

\begin{algorithm}[!htbp]
\caption{Path-Sensitive API Summary Construction}
\label{alg:api_path_summaries}
\small
\begin{algorithmic}[1]
\Require Candidate API operations $\mathcal A_c$, relevance set $D$, target access
\Ensure Path summaries $\mathcal P$
\State $\mathcal P\gets\varnothing$\label{line:api_init_begin}
\For{$a\in\mathcal A_c$}
    \State $K\gets\Call{Slice}{a,D}$\label{line:api_slice}
    \For{each path $p$ explored within $a$}
        \State $\sigma\gets\Call{SymbolicEntry}{a}$\label{line:api_state}
        \State $P\gets\Call{InitSummary}{a,p}$\label{line:api_init_end}
        \For{each step $q\in K$ occurring on $p$, in order}\label{line:api_steps_begin}
            \If{$q$ is not the target access}
                \State $(\sigma,P)\gets\Call{Step}{q,\sigma,P}$\label{line:api_step}
            \Else
                \State $\eta_i\gets\Call{AccessState}{q,\sigma}$\label{line:api_target}
                \If{$q$ is a read}
                    \State $\ell_i\gets\Call{Fresh}{\mathrm{type}(q)}$\label{line:api_read_value}
                    \State $(\sigma,P)\gets\Call{Read}{\sigma,P,\eta_i,\ell_i}$\label{line:api_read}
                \Else
                    \State $v_{\mathrm{store}}\gets\mathrm{value}(q,\sigma)$\label{line:api_write_value}
                    \State $(\sigma,P)\gets\Call{Write}{\sigma,P,\eta_i,v_{\mathrm{store}}}$\label{line:api_write}
                \EndIf
            \EndIf
        \EndFor\label{line:api_steps_end}
        \State $P.\mathrm{Status}\gets\Call{RecordedStatus}{a,p}$\label{line:api_status}
        \State $\mathcal P\gets\mathcal P\cup\{P\}$\label{line:api_record}
    \EndFor
\EndFor
\State \Return $\mathcal P$\label{line:api_return}
\end{algorithmic}
\end{algorithm}

\noindent\textbf{Preparing the Analysis.} \textsc{Slice} collects memory accesses and data uses related to $D$ in set $K$, including later uses of data derived from the target access (line~\ref{line:api_slice}). To preserve their dependencies, the slice includes the computations of their values, addresses, and sizes, together with the branch conditions that control their execution. Branches and internal functions with no relevant data use, update, or control condition are omitted.

For each path, \textsc{SymbolicEntry} initializes a state $\sigma$ with symbolic arguments and relevant fields (line~\ref{line:api_state}). We use $\sigma$ to evaluate operations along the path and $P$ to retain the relations needed to compose this call with others. The state tracks variable and field values, pointer targets, and each object's identity, size, ownership, and lifetime.

\noindent\textbf{Processing the Path.} For each path, we process its steps in $K$ in order, using \textsc{Step} for computations and calls other than the target access (line~\ref{line:api_step}). Assignments and memory operations update $\sigma$, while $P$ records how the resulting values and objects depend on their sources. These records include allocations, releases, copies, and outputs from internal calls, together with the API's returned value. At the target access, \textsc{AccessState} records the address, access size, and intended allocation in $\eta_i$ (line~\ref{line:api_target}). We analyze this access and the remaining path under execution conditions $\rho$ (\autoref{subsec:chain_and_harness}).

For a read, we represent the complete result by a fresh symbolic value $\ell_i$ to analyze how later operations depend on the data read (line~\ref{line:api_read_value}). The \textsc{Read} operation updates $\sigma$ with this value and records the access in $P$ (line~\ref{line:api_read}). We then follow uses of $\ell_i$ through the remainder of the path. For example, if a later statement stores $\ell_i$ in an object field, we record this data-flow relation in $P$. This relation guides the selection of later API calls that read the field when we extend the original harness.

For a write, the value to be stored is computed from the current state $\sigma$ as $v_{\mathrm{store}}$ (line~\ref{line:api_write_value}). The \textsc{Write} operation applies this value to update $\sigma$ and records the target access and written value in $P$ (line~\ref{line:api_write}).

\noindent\textbf{Recording the Summary.} When a path returns or analysis stops, we save $P$ as the summary $P_{a,p}$ (lines~\ref{line:api_status}--\ref{line:api_record}):
\begin{equation}
\begin{aligned}
    P_{a,p}=\langle &G_{a,p},\mathrm{Req}_{a,p},\mathrm{Eff}_{a,p},\mathrm{Ret}_{a,p},\\
                   &\mathrm{Life}_{a,p},\mathrm{Use}_{a,p},\mathrm{Status}_{a,p}\rangle.
\end{aligned}
\end{equation}

To compose a call with earlier calls, we must establish its path conditions $G_{a,p}$ and required state $\mathrm{Req}_{a,p}$. $G_{a,p}$ records branch choices, while $\mathrm{Req}_{a,p}$ identifies state and object bindings that the API needs but does not establish before use. These requirements determine what earlier calls or harness preparation must provide: initialized objects, valid lifetimes, and pointers bound to the same or different objects. We derive them from language rules, explicit API contracts, and internal-call preconditions.

The summary also records state changes and data flow along the path. $\mathrm{Eff}_{a,p}$ and $\mathrm{Ret}_{a,p}$ relate updated and returned values to the entry state and arguments. $\mathrm{Life}_{a,p}$ and $\mathrm{Use}_{a,p}$ retain allocations, releases, and data uses in path order, referring to the values and objects at each step. An allocation records the new object's size and handle or storage field, so later calls can refer to that object. Fills and copies relate destination bytes to their sources, with later writes updating these relations and releases ending object lifetimes.

We use $\mathrm{Status}_{a,p}$ to record where analysis stops and which steps remain unanalyzed (line~\ref{line:api_status}). When selecting calls in \autoref{subsec:design_sequences}, we use this status to check that their summaries cover the required state changes and data uses.

\subsection{Constructing Candidate API Sequences}
\label{subsec:design_sequences}

The summaries expose two ways to extend the original harness. Earlier calls can prepare objects and data for the target access, while continued execution can use the result of a target read. We construct candidates for each extension and combine compatible ones. A candidate $Q$ specifies the calls, selected paths, argument sources, and intended access or data use. Its selected region, write-value requirements, or read uses provide the conditions for assessment goals $g$, which are encoded and checked in \autoref{subsec:design_measurement}. Thus, a candidate is a plan to test a capability, with input values and actual effects still to be established.

\noindent\textbf{Establishing the initial sequence.} We form $Q_0$ by selecting a path $p_h$ for each call $h$ in $S_0$ and recovering its argument sources from $H_0$. For $t$, the selected path prefix ends at the target access. We use the summaries to add calls needed to prepare objects or supply a target-write value, placing each call before the one that uses its output. The path and argument relations also identify which allocation sizes, access indices, or other state values can depend on input. Later input solving selects their values within the API's requirements. This preserves the target operation while allowing its access range and surrounding state to vary.

\begin{algorithm}[!htbp]
\caption{Candidate API Sequence Construction}
\label{alg:sequence_construction}
\small
\begin{algorithmic}[1]
\Require Original harness $H_0$, recovered sequence $S_0$, target call $t$, candidate APIs $\mathcal A_c$, path summaries $\mathcal P$
\Ensure Candidate specifications $\mathcal Q$
\State Form $Q_0$ from $S_0$ with selected paths and argument sources\label{line:seq_prefix}
\State Include calls needed to prepare objects and target-write values\label{line:seq_dependencies}
\State $\mathcal Q\gets\{Q_0\}$; $\mathcal Q_R,\mathcal Q_O\gets\varnothing,\varnothing$\label{line:seq_initial_end}
\For{each region preparation plan from $\mathcal A_c$ and $\mathcal P$}\label{line:seq_regions_begin}
    \State Extend $Q_0$ with preparation calls before $t$\label{line:seq_region}
    \State Add the candidate to $\mathcal Q_R$
\EndFor\label{line:seq_regions_end}
\If{$t$ contains a target read}\label{line:seq_observations_begin}
    \For{each observation plan from $\mathcal A_c$ and $\mathcal P$}\label{line:seq_observer_plans}
        \State Extend $Q_0$ with the selected continuation of $t$ and any later calls\label{line:seq_observer}
        \State Add the candidate to $\mathcal Q_O$
    \EndFor\label{line:seq_observers_end}
    \For{each compatible pair in $\mathcal Q_R\times\mathcal Q_O$}\label{line:seq_combinations_begin}
        \State Combine the extensions with the prefix from $Q_0$\label{line:seq_combine}
        \State Add the combined candidate to $\mathcal Q$
    \EndFor\label{line:seq_combinations_end}
\EndIf
\State $\mathcal Q\gets\mathcal Q\cup\mathcal Q_R\cup\mathcal Q_O$\label{line:seq_collect}
\State Remove duplicate candidates from $\mathcal Q$
\State Assign each $Q$ a key $(k_1,\ldots,k_9)$ using {\def\sectionautorefname{Appendix}\autoref{app:candidate_ranking}}\label{line:seq_rank_key}
\State Order $\mathcal Q$ by candidate type and key using {\def\sectionautorefname{Appendix}\autoref{app:candidate_ranking}}\label{line:seq_rank_sort}
\State \Return $\mathcal Q$\label{line:seq_return}
\end{algorithmic}
\end{algorithm}

\noindent\textbf{Preparing objects and data.} Region preparation adds objects that the target access may reach. For each object selected from the allocation information in $\mathcal P$, we choose calls that allocate it, fill its contents, or release it. We insert these calls before $t$ and record the object's type, size, and required lifetime in the candidate. In the running example, this preparation supplies the live buffer whose data the target read should obtain. Whether the read reaches that buffer depends on the input and layout and is checked during execution. These candidates form $\mathcal Q_R$.

\noindent\textbf{Connecting read results to their uses.} For a target read, we first follow the result through the remainder of the target API path. If that path provides the selected use or output, the candidate records this continuation. If the result is stored in a field, we select later APIs whose summaries return, copy, or otherwise use the stored value, and add calls needed to establish their required state. For the running example, this connects the store into \texttt{ctx.saved} to an API that returns its contents. The observation candidates $\mathcal Q_O$ therefore specify a use of the target-read result within $t$ or in subsequent calls.

\noindent\textbf{Combining and selecting candidates.} \autoref{alg:sequence_construction} combines region and observation extensions when their argument sources and call orders are compatible. Each combination keeps the preparation before $t$ and the observation within its continuation or in later calls. It retains both sets of conditions for input solving. We collect and deduplicate the initial, region, observation, and combined candidates, then rank them for harness generation.

Under a limited budget, we prioritize combined candidates for OOB reads that require subsequent observation, since they connect a selected data source to its later use. For writes and reads with directly observable results, we prioritize region candidates. {\def\sectionautorefname{Appendix}\autoref{app:candidate_ranking}} gives the ranking and selection rules. The selected candidates specify what to execute and assess; the next phase turns those specifications into programs.

\subsection{Harness and Seed Generation}
\label{subsec:design_harnesses}

A candidate specifies calls and dependencies, but executing it requires concrete storage, argument expressions, and input handling. This phase implements each selected $Q$ as a harness $H_Q$ and obtains a seed input $x_{\mathrm{seed}}$ that reaches the target access. The seed provides a starting point for the capability search in the next phase.

\noindent\textbf{Making the plan executable.} We translate $Q$ into a program plan that specifies the C expressions and storage needed for its argument bindings. When an earlier call supplies an argument, the plan identifies the return value or output object to pass. For harness-supplied objects and buffers, it specifies types, sizes, initialization, and cleanup. For input-supplied values, it specifies their types and the API arguments or buffer contents they control. This makes the dependencies selected during composition explicit in the generated program.

\noindent\textbf{Generating and checking the harness.} We give the LLM the program plan, $H_0$, and relevant API declarations and source code. It implements the selected sequence, preserving the calls and recorded argument expressions. We check the generated source against the plan and compile it with the library. A failed check or compilation produces feedback for repair. The plan defines the API composition, while the LLM supplies the code needed to execute it.

\noindent\textbf{Obtaining a starting input.} We ask the LLM to generate $x_{\mathrm{seed}}$ from the harness's input format, API path conditions, and original input information. After checking its format, we run $H_Q$ to check the observed call sequence and target-access reachability. Failures guide seed or harness repair within the generation budget. Passing these checks establishes a runnable candidate that reaches the target access; input solving and execution validation must still establish the assessment goal.

\subsection{Input Solving and Execution Validation}
\label{subsec:design_measurement}

An input can change both the target access range and the allocation sizes that influence memory layout. Consequently, inputs proposed from API summaries must be tested to determine whether they produce the intended effect. For each generated harness, we combine constraint solving with execution feedback, refining the input when the access misses a selected region. The capability profile from \autoref{subsec:8d_metric} links the observed access, objects, values, and effects used to check the goal.

\noindent\textbf{Encoding the candidate's goals.} We express the candidate's selected region, write-value requirements, or read uses as assessment goals. A goal may combine several requirements, such as obtaining bytes from a live buffer and returning those bytes to the caller. For each $g$, we start from $x_{\mathrm{seed}}$ and combine the selected paths' symbolic relations with path conditions, required state, input ranges, and goal conditions in $C_{Q,g}(x)$. Solving these constraints proposes an input $\hat x_g$ for execution.

\noindent\textbf{Collecting execution evidence.} We run the harness to obtain $\tau=\tau(H_Q,\hat x_g;\rho)$ and construct its capability profile. Access and allocation records establish the offsets and ranges, accessed bytes $v_i$, and objects and lifetime states $\mathcal T_i$. For a read, $\mathcal S_i$ records uses of $\ell_i$ through field stores, memory operations, API returns, and outputs. For a write, it records the completed store, destination, and previous and stored bytes. Each goal is checked using the records from that execution.

\noindent\textbf{Checking regions and writes.} \autoref{tab:assessment_goals} lists the requirements that can compose a goal. For region overlap, we use $I_i^{\ast}$ to locate the OOB addresses and $\mathcal T_i$ to identify the objects and their states. The access must overlap the selected region's address range $B_g$. A write goal can additionally require a completed store covering a destination interval $D_g\subseteq B_g$, confirmed by $\mathcal S_i$, and written bytes satisfying a value requirement $\varphi_g$. For input-byte writes, we compare the stored bytes with their input sources. All requirements included in a goal must hold together.

\noindent\textbf{Checking uses of read data.} Let $U_g$ denote the set of uses required by the goal. We check that each use has a matching event in $\mathcal S_i$ within the target API's continuation or a later call. A disclosure goal specifically requires data from the OOB portion $v_i$ to reach a caller-visible output. Using only the valid bytes of $\ell_i$, or independently rereading the selected object, does not establish that connection. Data-flow records and output checks based on matching values or bytes are retained as distinct evidence, with the extent of each comparison and its execution settings recorded. {\def\sectionautorefname{Appendix}\autoref{app:measurement}} details runtime instrumentation, attribute measurement, and the scope of output checks.

\begin{table}[t]
\caption{Requirements within an assessment goal and their execution evidence. Range and value checks are paired with the recorded objects and completed operations.}
\label{tab:assessment_goals}
\centering
\small
\setlength{\tabcolsep}{3pt}
\renewcommand{\arraystretch}{1.15}
\begin{tabular}{@{}lcc@{}}
\toprule
Requirement & Condition & Evidence \\
\midrule
Region overlap & $(b_0+I_i^{\ast})\cap B_g\ne\varnothing$ & $I_i^{\ast},\mathcal T_i$ \\
\addlinespace[3pt]
Target write & $D_g\subseteq b_0+I_i^{\ast}$ & $I_i^{\ast},\mathcal T_i,\mathcal S_i$ \\
\addlinespace[3pt]
Stored value & $\varphi_g(v_i)=\mathrm{true}$ & $v_i,\mathcal S_i$ \\
\addlinespace[3pt]
Read-result use & $U_g\subseteq\mathcal S_i$ & $\mathcal S_i$ \\
\bottomrule
\end{tabular}
\end{table}

\noindent\textbf{Refining inputs with measured layout.} When the access misses the selected region, we first keep allocation-related inputs fixed and adjust the inputs controlling the access. The measured relative position provides a constraint for this next attempt. If the constraints cannot be satisfied, we change a permitted allocation size and discard the old distance constraint, since the layout may change. Each proposed input is executed again to check the resulting layout and effects.

Specifically, let $b_1$ and $s_1$ denote the base and size of the selected region's allocation, with relative offset $d=b_1-b_0$ from $o_0$. For a goal selecting this allocation, we add
\begin{equation}
    I_i^{\ast}(x)\cap[d,d+s_1)\ne\varnothing
\end{equation}
to $C_{Q,g}(x)$, where $I_i^{\ast}(x)$ is the OOB range computed from the symbolic access offset and size. We retain the path, state, and other goal constraints while solving again. If execution still misses the region, we update $d$ from the new measurements. If the constraints are unsatisfiable, we select another permitted allocation size and solve without the previous distance constraint. Search continues within the configured budget, and a goal is confirmed only when all its conditions hold in one execution.

\noindent\textbf{Confirming and reporting a capability.} The final checks connect the executable candidate to the search objective in \autoref{subsec:scope_rules}. Recovered API requirements enter the summary constraints and program plan, while source and execution checks examine the planned bindings, object preparation, and lifetimes. We also check that the execution follows $Q$ and satisfies $g$. We express acceptance as
\begin{equation}
\begin{aligned}
 &\operatorname{Accept}_{Q,g}(H_Q,\hat x_g,\rho,\tau)\\
 &\quad\iff\operatorname{Valid}_{\rho}(H_Q,\hat x_g)\\
 &\qquad\land\operatorname{Match}_{Q,\rho}(\tau)\land(\tau\models g).
\end{aligned}
\label{eq:result_acceptance}
\end{equation}

Here, $\operatorname{Valid}$ represents the API-use requirements defined in \autoref{subsec:scope_rules}. $\operatorname{Match}$ checks the calls, paths, argument bindings, and relation conditions specified by $Q$. The condition $\tau\models g$ requires the target OOB access and all selected effects to occur in that execution. The checks cover the requirements recovered by the analysis and the operations inspected during validation. When the goal is confirmed and all profile attributes are measurable, we return
\begin{equation}
    (H_Q,\hat x_g,\rho,\mathcal M(\tau)).
\end{equation}
The harness and input reproduce the assessed API use, while $\rho$, the profile, and the supporting trace identify the conditions and evidence for the capability. We also retain the symbolic relations with their applicable conditions and domains.

\section{Implementation}
\label{sec:implementation}

We implement \sys{} in Python with a C runtime for harness input and execution recording. Clang supplies source structure and field layouts, and a source-level symbolic interpreter constructs API path summaries. The LLM infers API-use requirements from declarations and source code and implements selected candidates as harnesses with JSON inputs. Z3~\cite{z3} solves their integer inputs. GDB~\cite{gdb_manual}, DataFlowSanitizer (DFSan)~\cite{dfsan}, and source hooks collect execution evidence for capability assessment. Source analysis, harness construction and input solving, and runtime measurement are detailed in {\def\sectionautorefname{Appendix}\autoref{app:path_summary}}, {\def\sectionautorefname{Appendix}\autoref{app:implementation_details}}, and {\def\sectionautorefname{Appendix}\autoref{app:measurement}}, respectively.

\section{Evaluation}
\label{sec:evaluation}

We evaluate \sys{} through four research questions:
\begin{enumerate}
    \item \textbf{RQ1:} What crash capabilities does \sys{} establish compared with existing assessment tools?
    \item \textbf{RQ2:} How does each stage of \sys{} support capability discovery?
    \item \textbf{RQ3:} What is the cost of using \sys{} to assess these crash capabilities?
    \item \textbf{RQ4:} What security impact do the capabilities discovered by \sys{} enable?
\end{enumerate}

\subsection{Experimental Setup}
\label{subsec:eval_setup}

We evaluate capability discovery using the same set of reproducible library crashes. We compare the baselines' reported results and use the same criteria to measure the security effects demonstrated by their PoCs.

\noindent\textbf{Benchmark.}
To study how different call sequences affect crash capabilities, we select open-source libraries with rich public APIs.
From these libraries, we select publicly reported OOB vulnerabilities with CVE identifiers.
We also require the vulnerable source version and an original harness and crashing input that reproduce the target access identified in the sanitizer report.
Our evaluation benchmark contains 21 CVEs from 15 libraries: 10 OOB writes and 11 OOB reads.
Each case supplies \sys{} with library source, public headers, the original harness, crashing input, and ASan report.

\phantomsection\label{para:eval_baselines}
\noindent\textbf{Baselines.}
We compare \sys{} with Evocatio~\cite{evocatio}, Sleuth~\cite{sleuth}, and Attacker Control~\cite{attacker_control}. All three baselines explore crash capabilities through the API calls in the original harness. We give each baseline the original harness and crashing input, with a ten-hour budget per case. We adjust build dependencies, compiler settings, and input paths to run the baselines on our benchmark. The analysis algorithms remain unchanged. We present the baselines' reported results in \autoref{tab:eval_capabilities_write} and \autoref{tab:eval_capabilities_read}. The descriptions below explain each baseline's method and reported counts.

\begin{enumerate}
\item \textbf{Evocatio} (Evo.) mutates the input to find more bug capabilities.
The Cr. column reports the number of unique crash inputs saved by Evocatio.
We take this count from its final fuzzing report and check it against the saved crash files.

\item \textbf{Sleuth} explores further along execution paths and across more code regions to find additional bug impacts.
The I/T column reports impact-location pairs and impact types.
We count the same impact type at two code locations as two pairs.
For example, $6/4$ means six pairs across four impact types.

\item \textbf{Attacker Control} (AC) uses symbolic constraints to find possible values of vulnerability parameters.
We report the number of possible access addresses and access sizes in the B/S column under AC.
Base and size denote the access's starting address and byte width, respectively.
For example, $337/1$ means 337 possible access addresses and one access size.
\end{enumerate}

T/O marks an analysis that reaches its time limit.
Err marks an analysis failure.
A dash in a baseline column means that the run has no usable report for that metric.
Sleuth runs out of memory during instrumentation for three SQLite cases.
Attacker Control raises an internal interval error for OpenJPEG and Expat.
For capability comparisons, each method retains the capabilities demonstrated by the original PoC, even when its analysis of a library fails.

\noindent\textbf{Metrics.}
We assess the security consequences of crashes in terms of object corruption, written values, and data disclosure. For writes, we check whether a crash can corrupt live objects and whether input bytes can reach the overwritten fields. For reads, we examine the types of data reached and whether that data reaches an output or a caller-accessible buffer. We record these effects using the capability profiles defined in \autoref{subsec:8d_metric}. For comparison, we replay the baseline PoCs with the benchmark harnesses and apply the same measurements.

\autoref{fig:eval_harness_comparison} compares capability coverage using four assessment conditions. ``Field writes'' modify pointer fields, scalar fields, or byte-array elements in live objects. ``Input to field'' requires such a write to store input bytes in the same execution. ``Read $\geq3$ types'' counts cases where the read reaches data of at least three distinct C types across the tested harnesses and inputs. ``Read outputs'' deliver the read data to printed output, a file, or a caller-accessible buffer.

In \Cref{tab:eval_capabilities_write,tab:eval_capabilities_read}, we summarize the eight-attribute profiles using 13 categories for accessed objects, written values, and uses of read data.
The life column records whether an accessed object is live or freed.
For writes, P, S, and H denote pointer fields, scalar fields, and heap headers.
Input bytes (IB) and internal data (ID) denote written values supplied by the input and the program, respectively.
For reads, P, S, and FL denote pointer data, scalar data, and free-list links.
Scalar data includes non-pointer fields and byte-array elements.
For read data, C marks use in a condition.
LB, CB, Pr, and F identify data reaching a library buffer, a caller-accessible buffer, printed output, and file output, respectively.

\noindent\textbf{Configuration.}
We run the experiments on Intel Xeon servers under 64-bit Ubuntu 26.04.1 LTS.
We use DeepSeek-V4.1-Flash-1017 for harness generation in the reported RQ1 runs.
For each case, we select up to ten ranked candidates for harness generation.
Source code and seed inputs are generated in separate phases, each allowing up to three attempts including the initial attempt.
For each goal, we allow up to 12 rounds of input solving and execution feedback.

\subsection{RQ1: Capability Discovery}
\label{subsec:eval_main}

We first compare \sys{} with the three assessment baselines to determine which capabilities API recomposition reveals beyond the original harness. We then compare with an LLM-only agent to assess the value of program analysis and constraint solving in guiding capability discovery.

\noindent\textbf{Baseline comparison.}
With a ten-hour budget per case, the baselines still miss security consequences revealed by \sys{}. Their search remains within the API uses provided by the original harness, so input variation and constraint solving cannot supply missing calls that prepare objects for corruption or expose read data. In contrast, by recomposing API calls, \sys{} establishes 53 capability observations across all 21 cases (\autoref{tab:eval_capabilities_write} and \autoref{tab:eval_capabilities_read}).

\begin{table}[!t]
\centering
\caption{Capability results: OOB writes.}
\label{tab:eval_capabilities_write}
\fontsize{8}{9.7}\selectfont
\setlength{\tabcolsep}{0pt}
\setlength{\extrarowheight}{0.3pt}
\renewcommand{\arraystretch}{1.02}
\begin{tabular}{@{}>{\raggedright\arraybackslash}m{38bp}>{\raggedright\arraybackslash}m{45bp}@{\hspace{3bp}}>{\centering\arraybackslash}m{17bp}>{\centering\arraybackslash}m{22bp}>{\centering\arraybackslash}m{19bp}@{\hspace{3bp}}>{\centering\arraybackslash}m{14bp}@{\hspace{1.5bp}}>{\centering\arraybackslash}m{11bp}>{\centering\arraybackslash}m{11bp}>{\centering\arraybackslash}m{11bp}@{\hspace{2.5bp}}>{\centering\arraybackslash}m{\dimexpr(\columnwidth-198bp)/2\relax}>{\centering\arraybackslash}m{\dimexpr(\columnwidth-198bp)/2\relax}@{}}
\toprule[0.5pt]
\multicolumn{2}{l}{Case} & \multicolumn{3}{c}{Baselines\textsuperscript{\textdagger}} & \multicolumn{6}{c}{\sys{}}\\
\cmidrule(l{1pt}r{1pt}){1-2}\cmidrule(l{1pt}r{1pt}){3-5}\cmidrule(l{1pt}r{1pt}){6-11}
 & & Evo. & Sleuth & AC & & \multicolumn{3}{c}{Target} & \multicolumn{2}{c}{Source}\\
\cmidrule(l{1pt}r{1pt}){7-9}\cmidrule(l{1pt}r{1pt}){10-11}
Library & CVE & Cr. & I/T & B/S & Life & P & S & H & IB & ID\\
\midrule[0.4pt]
Autotrace & 2017-9151 & 0 & 9/4 & T/O & L & -- & $\checkmark$ & -- & -- & $\checkmark$\\
pixman & 2022-44638 & 33 & 26/4 & T/O & L & $\checkmark$ & -- & -- & -- & $\checkmark$\\
OpenJPEG & 2024-56827 & 0 & 0/0 & Err & L & -- & -- & $\checkmark$ & -- & $\checkmark$\\
libarchive & 2025-64031 & 2 & 1/1 & T/O & L & $\checkmark$ & $\checkmark$ & -- & $\checkmark$ & --\\
wolfSSL & 2026-2646 & 2 & T/O & T/O & L & $\checkmark$ & $\checkmark$ & -- & $\checkmark$ & --\\
SQLite & 2026-11822 & 0 & Err & 1/1 & L & $\checkmark$ & $\checkmark$ & -- & $\checkmark$ & --\\
SQLite & 2026-11824 & 1 & Err & 1/1 & L & $\checkmark$ & $\checkmark$ & -- & $\checkmark$ & --\\
libtiff & 2026-12912 & 0 & 4/1 & 1/1 & L & $\checkmark$ & $\checkmark$ & $\checkmark$ & -- & $\checkmark$\\
Expat & 2026-56132 & 1 & 0/0 & Err & L & $\checkmark$ & -- & $\checkmark$ & -- & $\checkmark$\\
libevent & 2026-63388 & 0 & 0/0 & T/O & L & $\checkmark$ & $\checkmark$ & -- & \multicolumn{2}{c}{--}\\
\bottomrule[0.5pt]\end{tabular}
\par\vspace{4pt}\noindent\parbox{\linewidth}{%
\textit{Note.} \textsuperscript{\textdagger} See \hyperref[para:eval_baselines]{Baselines in Section~\ref*{subsec:eval_setup}}.
In the Life column, L = live and F = freed. $\checkmark$ = observed, -- = not reported or established.
For writes, P = pointer fields, S = scalar fields, H = heap headers, IB = input bytes, ID = internal data.
}
\end{table}

\begin{table}[!t]
\centering
\caption{Capability results: OOB reads.}
\label{tab:eval_capabilities_read}
\fontsize{8}{9.7}\selectfont
\setlength{\tabcolsep}{0pt}
\setlength{\extrarowheight}{0.3pt}
\renewcommand{\arraystretch}{1.02}
\begin{tabular}{@{}>{\raggedright\arraybackslash}m{38bp}>{\raggedright\arraybackslash}m{45bp}@{\hspace{3bp}}>{\centering\arraybackslash}m{17bp}>{\centering\arraybackslash}m{22bp}>{\centering\arraybackslash}m{19bp}@{\hspace{3bp}}>{\centering\arraybackslash}m{14bp}@{\hspace{1.5bp}}>{\centering\arraybackslash}m{9bp}>{\centering\arraybackslash}m{9bp}>{\centering\arraybackslash}m{11bp}@{\hspace{2.5bp}}>{\centering\arraybackslash}m{8.5bp}>{\centering\arraybackslash}m{11.5bp}>{\centering\arraybackslash}m{12bp}>{\centering\arraybackslash}m{9.5bp}>{\centering\arraybackslash}m{\dimexpr\columnwidth-235.5bp\relax}@{}}
\toprule[0.5pt]
\multicolumn{2}{l}{Case} & \multicolumn{3}{c}{Baselines\textsuperscript{\textdagger}} & \multicolumn{9}{c}{\sys{}}\\
\cmidrule(l{1pt}r{1pt}){1-2}\cmidrule(l{1pt}r{1pt}){3-5}\cmidrule(l{1pt}r{1pt}){6-14}
 & & Evo. & Sleuth & AC & & \multicolumn{3}{c}{Read} & \multicolumn{5}{c}{Use}\\
\cmidrule(l{1pt}r{1pt}){7-9}\cmidrule(l{1pt}r{1pt}){10-14}
Library & CVE & Cr. & I/T & B/S & Life & P & S & FL & C & LB & CB & Pr & F\\
\midrule[0.4pt]
libtiff & 2016-10269 & 0 & 2/1 & 1/1 & L/F & -- & $\checkmark$ & $\checkmark$ & -- & $\checkmark$ & -- & -- & $\checkmark$\\
libtiff & 2016-10270 & 0 & 2/1 & 1/1 & F & -- & -- & $\checkmark$ & $\checkmark$ & -- & -- & $\checkmark$ & --\\
libplist & 2017-5834 & 2 & 2/2 & 337/1 & L & -- & $\checkmark$ & -- & -- & -- & -- & -- & --\\
jbig2dec & 2017-7885 & 1 & -- & T/O & L/F & $\checkmark$ & $\checkmark$ & $\checkmark$ & -- & $\checkmark$ & -- & -- & --\\
FreeXL & 2018-7439 & 0 & 6/4 & T/O & L/F & $\checkmark$ & -- & $\checkmark$ & -- & $\checkmark$ & -- & -- & --\\
libarchive & 2025-5915 & 1 & 0/0 & 1/1 & F & -- & -- & $\checkmark$ & -- & $\checkmark$ & -- & -- & --\\
SQLite & 2025-7709 & 1 & Err & 1/1 & F & -- & -- & $\checkmark$ & -- & -- & -- & -- & --\\
QuickJS & 2025-12745 & 1 & T/O & T/O & L & $\checkmark$ & $\checkmark$ & -- & -- & $\checkmark$ & $\checkmark$ & -- & --\\
libarchive & 2026-4424 & 0 & 0/0 & 1/1 & L/F & -- & -- & $\checkmark$ & -- & -- & -- & -- & --\\
ytnef & 2026-111145 & 0 & 1/1 & T/O & L & -- & $\checkmark$ & -- & -- & -- & -- & -- & --\\
libdvdnav & 2026-112057 & 0 & 0/0 & T/O & L & -- & $\checkmark$ & -- & $\checkmark$ & -- & -- & -- & --\\
\bottomrule[0.5pt]\end{tabular}
\par\vspace{4pt}\noindent\parbox{\linewidth}{%
\textit{Note.} \textsuperscript{\textdagger} See \Cref{tab:eval_capabilities_write} for shared abbreviations and symbols.
For read data, P = pointer data, S = scalar data, FL = free-list links.
For uses, C = use in a condition, LB = library buffer, CB = caller-accessible buffer, Pr = printed output, F = file output.
}
\end{table}

\begin{figure}[t]
\centering
\includegraphics[width=\linewidth]{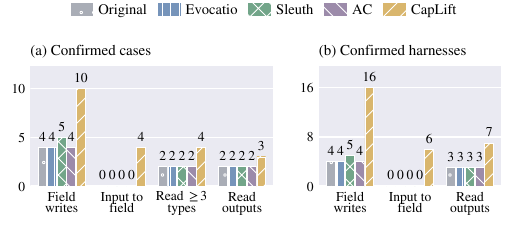}
\caption{Cases (a) and distinct harnesses (b) satisfying the assessment conditions.
Read $\geq3$ types: cases with at least three distinct source types across harnesses and inputs, including the original PoC and excluding synthetic objects.}
\label{fig:eval_harness_comparison}
\end{figure}

For writes, \sys{} confirms live-object field corruption in all ten write cases, doubling the coverage of the strongest baseline (\autoref{fig:eval_harness_comparison}). Furthermore, in four cases it confirms that input bytes overwrite these fields, a capability that none of the baselines demonstrates. This means that input data can alter library state through the corrupted fields. For example, in SQLite (CVE-2026-11822), two generated sequences use different allocation calls to place a live \texttt{sqlite3} object in the write range. In both executions, input-file bytes overwrite the object's \texttt{pVfs} pointer field. The two sequences thus show that this capability can arise under different library uses, giving maintainers concrete call sequences to compare with their applications. Overall, \sys{} produces 16 distinct harnesses demonstrating field corruption, compared with at most five for the baselines.

For reads, API use affects both the data reached and its visibility to the caller. \sys{} reaches at least three distinct C types in four cases, compared with two for each baseline. In addition to expanding the range of data reached, it demonstrates read outputs in seven distinct harnesses, compared with at most three for the baselines. In QuickJS, for example, the original harness triggers the OOB read but leaves the return value unused. By following that value into a buffer returned to the caller, the generated harness confirms a disclosure path absent from the original harness. Thus, leaving read data unused can hide a crash's disclosure capabilities. We examine the security impact of this disclosure in \autoref{subsec:eval_case}.

\noindent\textbf{LLM-only comparison.}
The comparison in Appendix~\ref{app:llm_agent} shows that \sys{} establishes capabilities in all 21 cases, compared with 14 for the LLM-only agent. Moreover, \sys{} uses 89.1\% fewer tokens. Together, these results show that program analysis and constraint solving improve capability coverage while reducing model consumption.

\takeaway{1}{The original harness limits the security consequences that the baselines can reveal. By recomposing API calls, \sys{} doubles live-object field-corruption coverage (10 cases versus at most 5) and confirms input-byte field overwrites in four cases where every baseline finds none. Exploring different API uses is therefore key to uncovering a bug's corruption and disclosure capabilities.}

\subsection{RQ2: Stage Results}
\label{subsec:eval_stages}

We next examine how API analysis, candidate selection, and execution feedback support the capability discoveries reported in RQ1. \autoref{tab:eval_stages_write} and \autoref{tab:eval_stages_read} trace these stages across all 21 cases.

\begin{table}[!t]
\caption{Stage results: OOB writes.}
\label{tab:eval_stages_write}
\centering
\fontsize{8}{9.6}\selectfont
\setlength{\tabcolsep}{0pt}
\setlength{\heavyrulewidth}{0.55pt}
\setlength{\lightrulewidth}{0.3pt}
\setlength{\cmidrulewidth}{0.3pt}
\renewcommand{\arraystretch}{1.13}
\begin{minipage}{\columnwidth}
\begin{tabular}{@{}>{\raggedright\arraybackslash}p{38bp}>{\raggedright\arraybackslash}p{43bp}@{\hspace{3bp}}>{\raggedleft\arraybackslash}p{20bp}>{\raggedleft\arraybackslash}p{19bp}>{\raggedleft\arraybackslash}p{25bp}@{\hspace{4bp}}>{\centering\arraybackslash}p{24bp}@{\hspace{3bp}}>{\raggedleft\arraybackslash}p{17bp}>{\raggedleft\arraybackslash}p{17bp}>{\raggedleft\arraybackslash}p{17bp}@{\hspace{1bp}}>{\raggedleft\arraybackslash}p{12bp}@{}}
\toprule
\multicolumn{2}{>{\raggedright\arraybackslash}p{81bp}}{\textbf{Case}} & \multicolumn{3}{>{\centering\arraybackslash}p{64bp}}{\textbf{Analysis}} & \multicolumn{1}{>{\centering\arraybackslash}p{24bp}}{\textbf{Cand.}} & \multicolumn{3}{>{\centering\arraybackslash}p{51bp}}{\textbf{Conf. goals}} & \multicolumn{1}{>{\centering\arraybackslash}p{12bp}}{\textbf{Rt}} \\
\cmidrule(lr){1-2}\cmidrule(lr){3-5}\cmidrule(lr){6-6}\cmidrule(lr){7-9}
Library & CVE & {\centering Pub\par} & {\centering Prof\par} & {\centering Paths\par} & {\centering Reg\par} & {\centering Ovl\par} & {\centering Wr\par} & {\centering Val\par} & \\
\midrule
Autotrace & 2017-9151 & 36 & 18 & 89 & 2 & 2 & 2 & 2 & 2 \\
pixman & 2022-44638 & 145 & 45 & 209 & 41 & 1 & 1 & 1 & 74 \\
OpenJPEG & 2024-56827 & 53 & 12 & 31 & 24 & 9 & 9 & 9 & 4 \\
libarchive & 2025-64031 & 453 & 305 & 2,077 & 4 & 1 & 1 & 1 & 1 \\
wolfSSL & 2026-2646 & 511 & 145 & 1,627 & 14 & 1 & 1 & 1 & 6 \\
SQLite & 2026-11822 & 296 & 5 & 8 & 4 & 2 & 2 & 2 & 0 \\
SQLite & 2026-11824 & 297 & 5 & 8 & 4 & 2 & 2 & 2 & 0 \\
libtiff & 2026-12912 & 194 & 77 & 1,281 & 6 & 2 & 2 & 2 & 1 \\
Expat & 2026-56132 & 68 & 6 & 28 & 2 & 2 & 2 & 2 & 0 \\
libevent & 2026-63388 & 424 & 208 & 1,041 & 6 & 1 & 1 & 1 & 0 \\
\midrule
\textbf{Subtotal} & 10 cases & \textbf{2,477} & \textbf{826} & \textbf{6,399} & \textbf{107} & \textbf{23} & \textbf{23} & \textbf{23} & \textbf{88} \\
\bottomrule\end{tabular}
\par\vspace{4pt}\noindent\parbox{\linewidth}{%
\textit{Note.} Pub = public APIs, Prof = profiled APIs, Cand.\ = candidates, Reg = region-preparation candidates.
Conf.\ goals = confirmed goals, Ovl = region-overlap goals, Wr = target-write goals, Val = stored-value goals.
Rt~=~feedback~retries.
}
\end{minipage}
\end{table}

\begin{table}[!t]
\caption{Stage results: OOB reads.}
\label{tab:eval_stages_read}
\centering
\fontsize{8}{9.6}\selectfont
\setlength{\tabcolsep}{0pt}
\setlength{\heavyrulewidth}{0.55pt}
\setlength{\lightrulewidth}{0.3pt}
\setlength{\cmidrulewidth}{0.3pt}
\renewcommand{\arraystretch}{1.13}
\begin{minipage}{\columnwidth}
\begin{tabular}{@{}>{\raggedright\arraybackslash}p{34.5bp}>{\raggedright\arraybackslash}p{43bp}@{\hspace{2bp}}>{\raggedleft\arraybackslash}p{18bp}>{\raggedleft\arraybackslash}p{16bp}>{\raggedleft\arraybackslash}p{21.5bp}@{\hspace{4bp}}>{\raggedleft\arraybackslash}p{18bp}>{\raggedleft\arraybackslash}p{16bp}>{\raggedleft\arraybackslash}p{20bp}@{\hspace{0bp}}>{\raggedleft\arraybackslash}p{17bp}>{\raggedleft\arraybackslash}p{17bp}@{\hspace{4bp}}>{\raggedleft\arraybackslash}p{12bp}@{}}
\toprule
\multicolumn{2}{>{\raggedright\arraybackslash}p{77.5bp}}{\textbf{Case}} & \multicolumn{3}{>{\centering\arraybackslash}p{55.5bp}}{\textbf{Analysis}} & \multicolumn{3}{>{\centering\arraybackslash}p{54bp}}{\textbf{Cand.}} & \multicolumn{2}{>{\centering\arraybackslash}p{34bp}}{\resizebox{34bp}{!}{\textbf{Conf. goals}}} & \multicolumn{1}{>{\centering\arraybackslash}p{12bp}}{\textbf{Rt}} \\
\cmidrule(lr){1-2}\cmidrule(lr){3-5}\cmidrule(lr){6-8}\cmidrule(lr){9-10}
Library & CVE & {\centering Pub\par} & {\centering Prof\par} & {\centering Paths\par} & {\centering Reg\par} & {\centering Obs\par} & {\centering Comb\par} & {\centering Ovl\par} & {\centering Out\par} & \\
\midrule
libtiff & 2016-10269 & 170 & 64 & 1,558 & 2 & 2 & 4 & 4 & 4 & 107 \\
libtiff & 2016-10270 & 170 & 58 & 1,543 & 1 & 3 & 3 & 1 & 1 & 0 \\
libplist & 2017-5834 & 54 & 41 & 84 & 3 & 0 & 0 & 1 & 0 & 5 \\
jbig2dec & 2017-7885 & 18 & 4 & 14 & 1 & 0 & 0 & 2 & 0 & 0 \\
FreeXL & 2018-7439 & 12 & 2 & 2 & 1 & 0 & 0 & 1 & 0 & 0 \\
libarchive & 2025-5915 & 452 & 308 & 2,080 & 1,797 & 0 & 0 & 1 & 0 & 14 \\
SQLite & 2025-7709 & 292 & 3 & 4 & 1 & 0 & 0 & 1 & 0 & 0 \\
QuickJS & 2025-12745 & 221 & 18 & 77 & 1 & 1 & 1 & 1 & 1 & 7 \\
libarchive & 2026-4424 & 453 & 307 & 2,081 & 1,797 & 0 & 0 & 1 & 0 & 14 \\
ytnef & 2026-111145 & 20 & 8 & 751 & 3 & 1 & 3 & 7 & 0 & 1 \\
libdvdnav & 2026-112057 & 91 & 37 & 196 & 3 & 1 & 3 & 2 & 0 & 2 \\
\midrule
\textbf{Subtotal} & 11 cases & \textbf{1,953} & \textbf{850} & \textbf{8,390} & \textbf{3,610} & \textbf{8} & \textbf{14} & \textbf{22} & \textbf{6} & \textbf{150} \\
\bottomrule\end{tabular}
\par\vspace{4pt}\noindent\parbox{\linewidth}{%
\textit{Note.} See \Cref{tab:eval_stages_write} for shared abbreviations.
Obs = observer candidates, Comb = combined region-preparation and observation candidates, Out~=~read-output~goals.
}
\end{minipage}
\end{table}

\noindent\textbf{API analysis and candidate construction.}
API analysis first narrows the set of calls considered for capability discovery, selecting 1,676 APIs (Prof) from 4,430 public APIs (Pub) for path analysis. This reduces the number of APIs requiring path analysis by about 62\%. Using the resulting summaries, candidate construction then identifies calls that prepare objects for the target access or expose the data it reads. The resulting region candidates (Reg) cover all 21 cases, with multiple candidates in 16 cases, providing alternative ways to prepare memory for the same target access. In addition, five read cases have observer candidates (Obs) and combined region and observation candidates (Comb), extending the search from reaching data to exposing it.

\noindent\textbf{Harness generation and validation.}
Candidate construction can produce far more plans than the generation budget allows. For example, each of the two libarchive read cases has 1,797 region candidates. We therefore select up to ten candidates per case using the ranking rules in Appendix~\ref{app:candidate_ranking}. Selection considers observation paths, preserved field updates, and object types, while retaining representatives from different candidate groups. This selection directs the limited generation budget toward API uses supported by the analysis.

For the selected candidates, generation checks first verify the calls and bindings, after which input solving and execution validation check the intended effects. Together, these stages produce harnesses that confirm region-overlap goals (Ovl) across all 21 cases. For writes, 23 harnesses across ten cases further confirm both target-write (Wr) and stored-value (Val) goals. In these executions, the access covers the selected interval and stores the specified source bytes, program constant, or computed value. For reads, six harnesses across three cases confirm read outputs (Out) through printing, file output, or a returned buffer.

\noindent\textbf{Feedback and repair.}
Feedback also helps turn initially unsuccessful candidates into harnesses that confirm capability goals. The feedback retries (Rt) include harness or seed revisions and additional validation trials. In QuickJS, for example, generation checks rejected the first harness because its input argument to \texttt{JS\_Eval} did not match the candidate's binding. After this binding was corrected, the harness passed the checks and produced the caller-visible disclosure. Thus, the analyzed API relations guide both candidate construction and the repair of generated code, helping the LLM implement the calls needed to demonstrate the capability.

\takeaway{2}{API analysis and execution feedback make capability discovery a directed, verifiable search. By guiding candidate selection and harness repair, \sys{} turns API relations into executable harnesses that establish concrete corruption and disclosure capabilities.}

\subsection{RQ3: Assessment Cost}
\label{subsec:eval_cost}

We next measure assessment time and model API cost across all 21 cases to assess the practicality of \sys{} for vulnerability triage. To identify the main sources of overhead, we divide elapsed time into analysis, candidate construction, harness generation and compilation, input solving, and execution validation. The harness generation and compilation stage includes instrumentation and trace checking of seed runs, while execution validation checks solved inputs against the assessment goals.

\begin{figure}[t]
\centering
\includegraphics[width=\columnwidth]{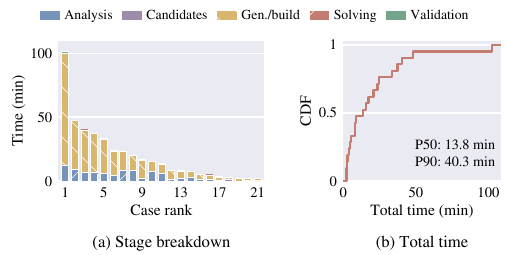}
\caption{Assessment cost for 21 cases. (a) Stage times for each case, ordered by decreasing total time. (b) Distribution of total time. Panel (a) excludes unassigned time (1.1\% of the total).}
\label{fig:eval_cost}
\end{figure}

\noindent\textbf{Assessment time.}
Most assessments finish within tens of minutes, including model generation and repair. Specifically, the median is 13.8 minutes, and the 90th percentile is 40.3 minutes. Across all 21 cases, runtimes range from 2.2 to 102.4 minutes (\autoref{fig:eval_cost}(b)).

Harness generation and compilation account for most of the total time at 75.6\%, followed by analysis at 21.5\% (\autoref{fig:eval_cost}(a)). By comparison, input solving and final goal validation together account for less than 3\%, so harness preparation and checking are the main targets for reducing assessment time. The longest assessment, libtiff (CVE-2016-10269), illustrates why these checks can be costly. In this case, instrumentation and trace checking take 82.1 of the 102.4 minutes because each of its nine harnesses produces over 2.2 million events.

\noindent\textbf{Model API cost.}
Model API charges are also low, averaging \$0.021 per case, with a median of \$0.015 and a maximum of \$0.081. These charges cover harness source and seed generation, which use a median of 192,710 input and output tokens per case and a maximum of 1,192,823. To estimate the charges, we apply DeepSeek-Flash's off-peak prices to the recorded usage, accounting for cache hits~\cite{deepseekpricing2026}.

\takeaway{3}{With a median assessment time of 13.8 minutes and an average model API cost of \$0.021 per case, \sys{} is practical for vulnerability triage. Harness preparation and checking dominate runtime, so they are the main targets for further speedups.}

\subsection{RQ4: Security Impact}
\label{subsec:eval_case}

We use QuickJS (CVE-2025-12745) to show how a discovered disclosure supports exploit development through libc-base recovery.

\noindent\textbf{Data disclosure.}
The original harness triggers the OOB read through \texttt{JS\_Eval} but discards its return value, so it leaves the use of the read data unexplored. The bug occurs because \texttt{ArrayBuffer.slice} copies data using a length computed before the source buffer shrinks. As a result, the OOB read copies 900 bytes from beyond the resized buffer into a new \texttt{ArrayBuffer}. By combining region preparation with observation, \sys{} exposes pointers through the buffer returned by \texttt{JS\_Eval}. Thus, the assessment reveals a disclosure capability that the original PoC does not demonstrate.

\begin{figure}[!t]
  \centering
  \includegraphics[width=0.82\columnwidth]{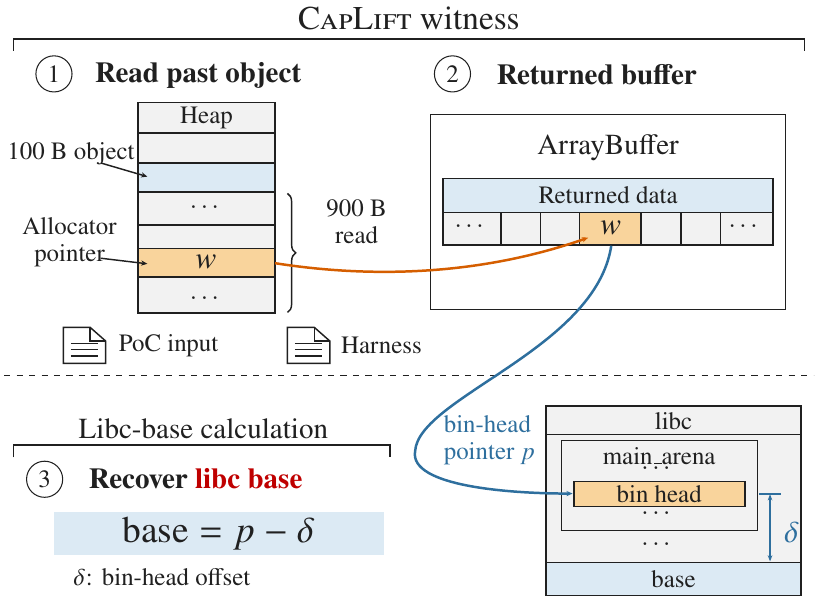}
  \caption{Libc-base recovery from an OOB read.}
  \label{fig:eval_libc_disclosure}
\end{figure}

\noindent\textbf{Libc-base recovery.}
The disclosed pointers further allow recovery of the libc base when the libc build is known. To demonstrate this, we add \texttt{JS\_GetArrayBuffer} in a follow-up analysis, extract the returned bytes, and identify a bin-head pointer in glibc's \texttt{main\_arena}. We then subtract the known bin-head offset to obtain the libc base (\autoref{fig:eval_libc_disclosure}). In all three recorded runs, the computed base matches the libc mapping in the same process. An attacker with this base and the known build can therefore locate libc code and data using their offsets. The disclosure thus removes the uncertainty in libc's load address introduced by address space layout randomization (ASLR), providing concrete address information for exploit construction.

\takeaway{4}{By exploring alternative API uses, \sys{} uncovers security consequences beyond those demonstrated by the original harness, providing actionable primitives for exploit development.}

\section{Discussion}
\label{sec:discussion}

\sys{} confirms capabilities under specific API sequences and execution conditions. However, its discovery coverage depends on the implementation's support for recovering call dependencies, constructing valid inputs, and recognizing outputs. The analysis and testing techniques discussed below could therefore broaden capability discovery. For capabilities already confirmed, maintainers can assess their relevance to an application by checking whether the required calls and execution conditions hold.

\noindent\textbf{Call dependencies.} We construct API sequences from object and state relations recovered through assignments, branches, field accesses, and resolved calls. An unresolved indirect call or an unsupported loop can hide a state update needed by a later API, causing the analysis to miss a valid sequence. Pointer and interprocedural value-flow analysis, as implemented in SVF~\cite{svf2016}, could help identify candidate call targets and trace objects across allocation wrappers and aliases. For loops, path-sensitive summaries such as those computed by Proteus~\cite{proteus2019} could capture updates across iterations. The recovered call targets, state updates, and object origins would supply the API summaries with additional dependencies for sequence construction.

\noindent\textbf{Input construction.} The solver adjusts integer inputs, including buffer sizes and fill values, while retaining byte strings and files from generated seeds. For structured inputs, format errors or inconsistent fields can prevent execution from reaching the target access even when the solved length or index satisfies the access constraints. WEIZZ~\cite{weizz2020} combines structure-aware mutation with checksum repair. We could use these techniques to update structured seeds alongside the solver's changes to access parameters. Execution feedback could then guide the next attempt. A parsing failure would prompt input repair, while an access that misses the selected object would prompt changes to access or allocation parameters, followed by a new layout measurement.

\noindent\textbf{Output recognition.} We track the uses of read data and check output content to confirm disclosure. Some buffer checks directly compare output bytes with the bytes read by the target access. This comparison may fail when the data is encoded, reordered, or split across outputs. Sdft~\cite{sdft2021} derives library-function taint rules from control and data dependencies. We could use similar summaries to propagate labels through transformation functions and associate output fragments with the target read. Parsers and decoders for known formats could then reconstruct the data for comparison with the bytes read in that execution. Data-flow tracking would establish the source of the output, and content checks would identify the bytes actually disclosed.

\noindent\textbf{Practical use.} Maintainers can compare a generated harness with application code to check whether the application permits the required call order, control over inputs, and object preparation. Our output checks include a run without ASan or DFSan, but the application's build, allocator, and allocation history may differ. Maintainers should therefore reproduce the effect in the application's environment. They can then assess the impact by examining the disclosed data or tracing subsequent uses of a modified field. The harness and input can also serve as a regression test after a patch.

\section{Related Work}
\label{sec:related}

\noindent\textbf{Crash Capability Assessment.} Evocatio~\cite{evocatio}, Sleuth~\cite{sleuth}, and Attacker Control~\cite{attacker_control} explore capabilities through input mutation, path exploration, and symbolic constraints, respectively, within existing harnesses. Kernel analyses explore additional impacts~\cite{syzscope,grebe} and downstream exploitability~\cite{syzbridge2024}, while K-LEAK~\cite{kleak} constructs cross-call disclosure paths. \sys{} uses cross-call relations to connect object preparation and data use around a fixed OOB access, constructing API sequences for a specified capability goal.

\noindent\textbf{Library API Testing and Harness Generation.} Library testing requires usable API sequences~\cite{nexzzer2025,liberator2025,rubick2023}. Harness generators reuse consumer code~\cite{fudge,fuzzgen,wildsync2025}, tests~\cite{utopia}, or executions~\cite{winnie,invivo2025}. Other tools recover internal calling contexts~\cite{afgen2024} or fuzz function slices to filter static-analysis warnings~\cite{fuzzslice2024}. To construct valid calls, tools use API dependencies~\cite{apicraft}, usage rules~\cite{appminer2024,gptaid2025,hopper}, and type or reference relations~\cite{rpg2024,fries2024,minerva2022}. LLM approaches generate harnesses~\cite{llm_fuzzdriver_study2024,deepsurf2026,promptfuzz,promefuzz}, inputs~\cite{fuzz4all2024}, or input generators~\cite{gentoo2026}. \sys{} additionally preserves a reported target access and checks that its execution demonstrates a specified security effect.

\noindent\textbf{Exploit Generation and Heap Layout.} Exploit generation turns memory errors into attacks~\cite{einstein2024,retspill2023} through symbolic execution~\cite{mayhem}, path exploration~\cite{revery}, or OOB-write capabilities~\cite{koobe}, calls useful for use-after-free exploitation~\cite{fuze}, and kernel object replacement~\cite{dirtycred2022,dirtyfree2026}. Heap techniques arrange objects~\cite{bagua2023,slubstick2024}, search operation sequences for target layouts~\cite{maze}, or analyze allocator exploitability~\cite{heaphopper}. \sys{} discovers capabilities under alternative library API uses and supplies reproducible harnesses and inputs for further exploitability analysis.

\section{Conclusion}
\label{sec:conclusion}

The original harness alone is insufficient to characterize a library bug's security impact.
We presented \sys{}, which formalizes crash capabilities and recomposes API calls to assess security effects under alternative library uses.
Our evaluation on 21 CVEs across 15 libraries shows that \sys{} exposes security consequences beyond those revealed by existing assessment tools.
By making these consequences reproducible through runnable harnesses and inputs, \sys{} provides concrete evidence for judging vulnerability impact and prioritizing repairs.

\bibliographystyle{IEEEtran}
\bibliography{refs}

% Generated by IEEEtran.bst, version: 1.14 (2015/08/26)
\begin{thebibliography}{10}
\providecommand{\url}[1]{#1}
\csname url@samestyle\endcsname
\providecommand{\newblock}{\relax}
\providecommand{\bibinfo}[2]{#2}
\providecommand{\BIBentrySTDinterwordspacing}{\spaceskip=0pt\relax}
\providecommand{\BIBentryALTinterwordstretchfactor}{4}
\providecommand{\BIBentryALTinterwordspacing}{\spaceskip=\fontdimen2\font plus
\BIBentryALTinterwordstretchfactor\fontdimen3\font minus
  \fontdimen4\font\relax}
\providecommand{\BIBforeignlanguage}[2]{{%
\expandafter\ifx\csname l@#1\endcsname\relax
\typeout{** WARNING: IEEEtran.bst: No hyphenation pattern has been}%
\typeout{** loaded for the language `#1'. Using the pattern for}%
\typeout{** the default language instead.}%
\else
\language=\csname l@#1\endcsname
\fi
#2}}
\providecommand{\BIBdecl}{\relax}
\BIBdecl

\bibitem{ossfuzz_study}
\BIBentryALTinterwordspacing
Z.~Y. Ding and C.~Le~Goues, ``An empirical study of {OSS-Fuzz} bugs,'' in
  \emph{2021 IEEE/ACM 18th International Conference on Mining Software
  Repositories (MSR)}, 2021, pp. 131--142. [Online]. Available:
  \url{https://doi.org/10.1109/MSR52588.2021.00026}
\BIBentrySTDinterwordspacing

\bibitem{ossfuzz_codemender2026}
\BIBentryALTinterwordspacing
A.~Kilian and D.~Ingram, ``{From Finding to Fixing: Reducing maintainer burden
  with automated patches},'' Google Security Blog, Jul. 2026, published July
  29, 2026. Accessed November 15, 2026. [Online]. Available:
  \url{https://blog.google/security/from-finding-to-fixing-reducing-maintainer-burden-with-automated-patches/}
\BIBentrySTDinterwordspacing

\bibitem{asan}
\BIBentryALTinterwordspacing
K.~Serebryany, D.~Bruening, A.~Potapenko, and D.~Vyukov, ``{AddressSanitizer}:
  A fast address sanity checker,'' in \emph{2012 USENIX Annual Technical
  Conference (USENIX ATC 12)}.\hskip 1em plus 0.5em minus 0.4em\relax Boston,
  MA: USENIX Association, Jun. 2012, pp. 309--318. [Online]. Available:
  \url{https://www.usenix.org/conference/atc12/technical-sessions/presentation/serebryany}
\BIBentrySTDinterwordspacing

\bibitem{evocatio}
\BIBentryALTinterwordspacing
Z.~Jiang, S.~Gan, A.~Herrera, F.~Toffalini, L.~Romerio, C.~Tang, M.~Egele,
  C.~Zhang, and M.~Payer, ``{Evocatio: Conjuring Bug Capabilities from a Single
  PoC},'' in \emph{Proceedings of the 2022 ACM SIGSAC Conference on Computer
  and Communications Security}, ser. CCS '22.\hskip 1em plus 0.5em minus
  0.4em\relax New York, NY, USA: Association for Computing Machinery, 2022, pp.
  1599--1613. [Online]. Available:
  \url{https://doi.org/10.1145/3548606.3560575}
\BIBentrySTDinterwordspacing

\bibitem{syzscope}
\BIBentryALTinterwordspacing
X.~Zou, G.~Li, W.~Chen, H.~Zhang, and Z.~Qian, ``{SyzScope}: Revealing
  {High-Risk} security impacts of {Fuzzer-Exposed} bugs in {Linux} kernel,'' in
  \emph{31st USENIX Security Symposium (USENIX Security 22)}.\hskip 1em plus
  0.5em minus 0.4em\relax Boston, MA: USENIX Association, Aug. 2022, pp.
  3201--3217. [Online]. Available:
  \url{https://www.usenix.org/conference/usenixsecurity22/presentation/zou}
\BIBentrySTDinterwordspacing

\bibitem{attacker_control}
\BIBentryALTinterwordspacing
G.~Lacombe and S.~Bardin, ``{Attacker Control and Bug Prioritization},'' in
  \emph{34th USENIX Security Symposium (USENIX Security 25)}.\hskip 1em plus
  0.5em minus 0.4em\relax Seattle, WA: USENIX Association, Aug. 2025, pp.
  4541--4560. [Online]. Available:
  \url{https://www.usenix.org/conference/usenixsecurity25/presentation/lacombe}
\BIBentrySTDinterwordspacing

\bibitem{ossfuzz_disclosure}
\BIBentryALTinterwordspacing
{Google}, ``{Bug Disclosure Guidelines},'' OSS-Fuzz documentation, accessed
  November 18, 2026. [Online]. Available:
  \url{https://google.github.io/oss-fuzz/getting-started/bug-disclosure-guidelines/}
\BIBentrySTDinterwordspacing

\bibitem{sleuth}
\BIBentryALTinterwordspacing
H.~Wei, L.~Chen, Z.~Zhang, G.~Shi, and D.~Meng, ``{Sleuth: A Switchable
  Dual-Mode Fuzzer to Investigate Bug Impacts Following a Single PoC},'' in
  \emph{Proceedings of the 33rd ACM SIGSOFT International Symposium on Software
  Testing and Analysis}, ser. ISSTA 2024.\hskip 1em plus 0.5em minus
  0.4em\relax New York, NY, USA: Association for Computing Machinery, 2024, pp.
  730--742. [Online]. Available: \url{https://doi.org/10.1145/3650212.3680316}
\BIBentrySTDinterwordspacing

\bibitem{ossfuzz_setup}
\BIBentryALTinterwordspacing
{Google}, ``{Setting up a new project},'' OSS-Fuzz documentation, accessed
  November 18, 2026. [Online]. Available:
  \url{https://google.github.io/oss-fuzz/getting-started/new-project-guide/}
\BIBentrySTDinterwordspacing

\bibitem{apicraft}
\BIBentryALTinterwordspacing
C.~Zhang, X.~Lin, Y.~Li, Y.~Xue, J.~Xie, H.~Chen, X.~Ying, J.~Wang, and Y.~Liu,
  ``{APICraft}: Fuzz driver generation for closed-source {SDK} libraries,'' in
  \emph{30th USENIX Security Symposium (USENIX Security 21)}.\hskip 1em plus
  0.5em minus 0.4em\relax USENIX Association, Aug. 2021, pp. 2811--2828.
  [Online]. Available:
  \url{https://www.usenix.org/conference/usenixsecurity21/presentation/zhang-cen}
\BIBentrySTDinterwordspacing

\bibitem{kleak}
\BIBentryALTinterwordspacing
Z.~Liang, X.~Zou, C.~Song, and Z.~Qian, ``{{K-LEAK}: Towards Automating the
  Generation of Multi-Step Infoleak Exploits against the {Linux} Kernel},'' in
  \emph{Proceedings 2024 Network and Distributed System Security Symposium},
  2024. [Online]. Available: \url{https://doi.org/10.14722/ndss.2024.24935}
\BIBentrySTDinterwordspacing

\bibitem{alphaexp2023}
\BIBentryALTinterwordspacing
R.~Wang, K.~Chen, C.~Zhang, Z.~Pan, Q.~Li, S.~Qin, S.~Xu, M.~Zhang, and Y.~Li,
  ``{AlphaEXP}: An expert system for identifying {Security-Sensitive} kernel
  objects,'' in \emph{32nd USENIX Security Symposium (USENIX Security
  23)}.\hskip 1em plus 0.5em minus 0.4em\relax Anaheim, CA: USENIX Association,
  Aug. 2023, pp. 4229--4246. [Online]. Available:
  \url{https://www.usenix.org/conference/usenixsecurity23/presentation/wang-ruipeng}
\BIBentrySTDinterwordspacing

\bibitem{cve_oobread}
\BIBentryALTinterwordspacing
{Red Hat}, ``{CVE-2026-56210},'' CVE Program, 2026, accessed November 15, 2026.
  [Online]. Available: \url{https://www.cve.org/CVERecord?id=CVE-2026-56210}
\BIBentrySTDinterwordspacing

\bibitem{cve_oobwrite}
\BIBentryALTinterwordspacing
{Red Hat}, ``{CVE-2026-56209},'' CVE Program, 2026, accessed November 15, 2026.
  [Online]. Available: \url{https://www.cve.org/CVERecord?id=CVE-2026-56209}
\BIBentrySTDinterwordspacing

\bibitem{z3}
\BIBentryALTinterwordspacing
L.~de~Moura and N.~Bj{\o}rner, ``{Z3}: An efficient {SMT} solver,'' in
  \emph{Tools and Algorithms for the Construction and Analysis of Systems},
  ser. Lecture Notes in Computer Science, C.~R. Ramakrishnan and J.~Rehof,
  Eds., vol. 4963.\hskip 1em plus 0.5em minus 0.4em\relax Berlin, Heidelberg:
  Springer Berlin Heidelberg, 2008, pp. 337--340. [Online]. Available:
  \url{https://doi.org/10.1007/978-3-540-78800-3_24}
\BIBentrySTDinterwordspacing

\bibitem{gdb_manual}
\BIBentryALTinterwordspacing
R.~Stallman, R.~Pesch, S.~Shebs \emph{et~al.}, \emph{{Debugging with {GDB}: The
  {GNU} Source-Level Debugger}}, 10th~ed., Free Software Foundation, accessed
  November 15, 2026. [Online]. Available:
  \url{https://sourceware.org/gdb/current/onlinedocs/gdb.html/}
\BIBentrySTDinterwordspacing

\bibitem{dfsan}
\BIBentryALTinterwordspacing
{The Clang Team}, ``{DataFlowSanitizer},'' Clang documentation, accessed
  November 15, 2026. [Online]. Available:
  \url{https://clang.llvm.org/docs/DataFlowSanitizer.html}
\BIBentrySTDinterwordspacing

\bibitem{deepseekpricing2026}
{DeepSeek}, ``Models \& pricing,''
  \url{https://api-docs.deepseek.com/quick_start/pricing/}, 2026, accessed:
  November 15, 2026.

\bibitem{svf2016}
\BIBentryALTinterwordspacing
Y.~Sui and J.~Xue, ``{SVF: Interprocedural Static Value-Flow Analysis in
  LLVM},'' in \emph{Proceedings of the 25th International Conference on
  Compiler Construction}.\hskip 1em plus 0.5em minus 0.4em\relax Association
  for Computing Machinery, 2016, pp. 265--266. [Online]. Available:
  \url{https://doi.org/10.1145/2892208.2892235}
\BIBentrySTDinterwordspacing

\bibitem{proteus2019}
\BIBentryALTinterwordspacing
X.~Xie, B.~Chen, L.~Zou, Y.~Liu, W.~Le, and X.~Li, ``{Automatic Loop
  Summarization via Path Dependency Analysis},'' \emph{IEEE Transactions on
  Software Engineering}, vol.~45, no.~6, pp. 537--557, 2019. [Online].
  Available: \url{https://doi.org/10.1109/TSE.2017.2788018}
\BIBentrySTDinterwordspacing

\bibitem{weizz2020}
\BIBentryALTinterwordspacing
A.~Fioraldi, D.~C. D'Elia, and E.~Coppa, ``{WEIZZ: Automatic Grey-Box Fuzzing
  for Structured Binary Formats},'' in \emph{Proceedings of the 29th ACM
  SIGSOFT International Symposium on Software Testing and Analysis}.\hskip 1em
  plus 0.5em minus 0.4em\relax Association for Computing Machinery, 2020, pp.
  1--13. [Online]. Available: \url{https://doi.org/10.1145/3395363.3397372}
\BIBentrySTDinterwordspacing

\bibitem{sdft2021}
\BIBentryALTinterwordspacing
X.~Kan, C.~Sun, S.~Liu, Y.~Huang, G.~Tan, S.~Ma, and Y.~Zhang, ``{Sdft: A
  PDG-based Summarization for Efficient Dynamic Data Flow Tracking},'' in
  \emph{2021 IEEE 21st International Conference on Software Quality,
  Reliability and Security (QRS)}.\hskip 1em plus 0.5em minus 0.4em\relax IEEE,
  2021, pp. 702--713. [Online]. Available:
  \url{https://doi.org/10.1109/QRS54544.2021.00080}
\BIBentrySTDinterwordspacing

\bibitem{grebe}
\BIBentryALTinterwordspacing
Z.~Lin, Y.~Chen, Y.~Wu, D.~Mu, C.~Yu, X.~Xing, and K.~Li, ``{GREBE}: Unveiling
  exploitation potential for {Linux} kernel bugs,'' in \emph{2022 IEEE
  Symposium on Security and Privacy (SP)}, 2022, pp. 2078--2095. [Online].
  Available: \url{https://doi.org/10.1109/SP46214.2022.9833683}
\BIBentrySTDinterwordspacing

\bibitem{syzbridge2024}
\BIBentryALTinterwordspacing
X.~Zou, Y.~Hao, Z.~Zhang, J.~Pu, W.~Chen, and Z.~Qian, ``{SyzBridge: Bridging
  the Gap in Exploitability Assessment of Linux Kernel Bugs in the Linux
  Ecosystem},'' in \emph{Proceedings 2024 Network and Distributed System
  Security Symposium}, 2024. [Online]. Available:
  \url{https://doi.org/10.14722/ndss.2024.24926}
\BIBentrySTDinterwordspacing

\bibitem{nexzzer2025}
\BIBentryALTinterwordspacing
J.~Lin, Q.~Zhang, J.~Li, C.~Sun, H.~Zhou, C.~Luo, and C.~Qian, ``{Automatic
  Library Fuzzing through API Relation Evolvement},'' in \emph{Proceedings 2025
  Network and Distributed System Security Symposium}, 2025. [Online].
  Available: \url{https://doi.org/10.14722/ndss.2025.240750}
\BIBentrySTDinterwordspacing

\bibitem{liberator2025}
\BIBentryALTinterwordspacing
F.~Toffalini, N.~Badoux, Z.~Tsinadze, and M.~Payer, ``Liberating libraries
  through automated fuzz driver generation: Striking a balance without consumer
  code,'' \emph{Proc. ACM Softw. Eng.}, vol.~2, no. FSE, pp. 2123--2145, Jun.
  2025. [Online]. Available: \url{https://doi.org/10.1145/3729365}
\BIBentrySTDinterwordspacing

\bibitem{rubick2023}
\BIBentryALTinterwordspacing
C.~Zhang, Y.~Li, H.~Zhou, X.~Zhang, Y.~Zheng, X.~Zhan, X.~Xie, X.~Luo, X.~Li,
  Y.~Liu, and S.~M. Habib, ``{Automata-Guided Control-Flow-Sensitive Fuzz
  Driver Generation},'' in \emph{32nd USENIX Security Symposium (USENIX
  Security 23)}.\hskip 1em plus 0.5em minus 0.4em\relax USENIX Association,
  Aug. 2023, pp. 2867--2884. [Online]. Available:
  \url{https://www.usenix.org/conference/usenixsecurity23/presentation/zhang-cen}
\BIBentrySTDinterwordspacing

\bibitem{fudge}
\BIBentryALTinterwordspacing
D.~Babi{\'c}, S.~Bucur, Y.~Chen, F.~Ivan{\v c}i{\'c}, T.~King, M.~Kusano,
  C.~Lemieux, L.~Szekeres, and W.~Wang, ``{FUDGE}: fuzz driver generation at
  scale,'' in \emph{Proceedings of the 2019 27th ACM Joint Meeting on European
  Software Engineering Conference and Symposium on the Foundations of Software
  Engineering}, ser. ESEC/FSE 2019.\hskip 1em plus 0.5em minus 0.4em\relax New
  York, NY, USA: Association for Computing Machinery, 2019, pp. 975--985.
  [Online]. Available: \url{https://doi.org/10.1145/3338906.3340456}
\BIBentrySTDinterwordspacing

\bibitem{fuzzgen}
\BIBentryALTinterwordspacing
K.~Ispoglou, D.~Austin, V.~Mohan, and M.~Payer, ``{FuzzGen}: Automatic fuzzer
  generation,'' in \emph{29th USENIX Security Symposium (USENIX Security
  20)}.\hskip 1em plus 0.5em minus 0.4em\relax USENIX Association, Aug. 2020,
  pp. 2271--2287. [Online]. Available:
  \url{https://www.usenix.org/conference/usenixsecurity20/presentation/ispoglou}
\BIBentrySTDinterwordspacing

\bibitem{wildsync2025}
\BIBentryALTinterwordspacing
W.-C. Wu, S.~Nagy, and C.~Hauser, ``{WildSync: Automated Fuzzing Harness
  Synthesis via Wild API Usage Recovery},'' \emph{Proc. ACM Softw. Eng.},
  vol.~2, no. ISSTA, pp. 963--984, Jun. 2025. [Online]. Available:
  \url{https://doi.org/10.1145/3728918}
\BIBentrySTDinterwordspacing

\bibitem{utopia}
\BIBentryALTinterwordspacing
B.~Jeong, J.~Jang, H.~Yi, J.~Moon, J.~Kim, I.~Jeon, T.~Kim, W.~Shim, and Y.~H.
  Hwang, ``{UTopia}: Automatic generation of fuzz driver using unit tests,'' in
  \emph{2023 IEEE Symposium on Security and Privacy (SP)}, 2023, pp.
  2676--2692. [Online]. Available:
  \url{https://doi.org/10.1109/SP46215.2023.10179394}
\BIBentrySTDinterwordspacing

\bibitem{winnie}
\BIBentryALTinterwordspacing
J.~Jung, S.~Tong, H.~Hu, J.~Lim, Y.~Jin, and T.~Kim, ``{{WINNIE}: Fuzzing
  Windows Applications with Harness Synthesis and Fast Cloning},'' in
  \emph{Proceedings 2021 Network and Distributed System Security Symposium},
  2021. [Online]. Available: \url{https://doi.org/10.14722/ndss.2021.24334}
\BIBentrySTDinterwordspacing

\bibitem{invivo2025}
\BIBentryALTinterwordspacing
O.~Galland and M.~Böhme, ``Invivo fuzzing by amplifying actual executions,''
  in \emph{2025 IEEE/ACM 47th International Conference on Software Engineering
  (ICSE)}, 2025, pp. 1566--1578. [Online]. Available:
  \url{https://doi.org/10.1109/ICSE55347.2025.00172}
\BIBentrySTDinterwordspacing

\bibitem{afgen2024}
\BIBentryALTinterwordspacing
Y.~Liu, Y.~Wang, X.~Jia, Z.~Zhang, and P.~Su, ``{AFGen: Whole-Function Fuzzing
  for Applications and Libraries},'' in \emph{2024 IEEE Symposium on Security
  and Privacy (SP)}, 2024, pp. 1901--1919. [Online]. Available:
  \url{https://doi.org/10.1109/SP54263.2024.00011}
\BIBentrySTDinterwordspacing

\bibitem{fuzzslice2024}
\BIBentryALTinterwordspacing
A.~Murali, N.~Mathews, M.~Alfadel, M.~Nagappan, and M.~Xu, ``{FuzzSlice}:
  Pruning false positives in static analysis warnings through function-level
  fuzzing,'' in \emph{Proceedings of the IEEE/ACM 46th International Conference
  on Software Engineering}, ser. ICSE '24.\hskip 1em plus 0.5em minus
  0.4em\relax New York, NY, USA: Association for Computing Machinery, 2024, pp.
  1--13. [Online]. Available: \url{https://doi.org/10.1145/3597503.3623321}
\BIBentrySTDinterwordspacing

\bibitem{appminer2024}
\BIBentryALTinterwordspacing
J.~Jiang, J.~Wu, X.~Ling, T.~Luo, S.~Qu, and Y.~Wu, ``{APP-Miner}: Detecting
  {API} misuses via automatically mining {API} path patterns,'' in \emph{2024
  IEEE Symposium on Security and Privacy (SP)}, 2024, pp. 4034--4052. [Online].
  Available: \url{https://doi.org/10.1109/SP54263.2024.00043}
\BIBentrySTDinterwordspacing

\bibitem{gptaid2025}
\BIBentryALTinterwordspacing
J.~Liu, Y.~Yang, K.~Chen, and M.~Lin, ``{Generating API Parameter Security
  Rules with LLM for API Misuse Detection},'' in \emph{Proceedings 2025 Network
  and Distributed System Security Symposium}, 2025. [Online]. Available:
  \url{https://doi.org/10.14722/ndss.2025.230465}
\BIBentrySTDinterwordspacing

\bibitem{hopper}
\BIBentryALTinterwordspacing
P.~Chen, Y.~Xie, Y.~Lyu, Y.~Wang, and H.~Chen, ``Hopper: Interpretative fuzzing
  for libraries,'' in \emph{Proceedings of the 2023 ACM SIGSAC Conference on
  Computer and Communications Security}, ser. CCS '23.\hskip 1em plus 0.5em
  minus 0.4em\relax New York, NY, USA: Association for Computing Machinery,
  2023, pp. 1600--1614. [Online]. Available:
  \url{https://doi.org/10.1145/3576915.3616610}
\BIBentrySTDinterwordspacing

\bibitem{rpg2024}
\BIBentryALTinterwordspacing
Z.~Xu, B.~Wu, C.~Wen, B.~Zhang, S.~Qin, and M.~He, ``{RPG: Rust Library Fuzzing
  with Pool-based Fuzz Target Generation and Generic Support},'' in
  \emph{Proceedings of the IEEE/ACM 46th International Conference on Software
  Engineering}, ser. ICSE '24.\hskip 1em plus 0.5em minus 0.4em\relax New York,
  NY, USA: Association for Computing Machinery, 2024, pp. 1--13. [Online].
  Available: \url{https://doi.org/10.1145/3597503.3639102}
\BIBentrySTDinterwordspacing

\bibitem{fries2024}
\BIBentryALTinterwordspacing
X.~Yin, Y.~Feng, Q.~Shi, Z.~Liu, H.~Liu, and B.~Xu, ``{FRIES}: Fuzzing {Rust}
  library interactions via efficient ecosystem-guided target generation,'' in
  \emph{Proceedings of the 33rd ACM SIGSOFT International Symposium on Software
  Testing and Analysis}, ser. ISSTA 2024.\hskip 1em plus 0.5em minus
  0.4em\relax New York, NY, USA: Association for Computing Machinery, 2024, pp.
  1137--1148. [Online]. Available:
  \url{https://doi.org/10.1145/3650212.3680348}
\BIBentrySTDinterwordspacing

\bibitem{minerva2022}
\BIBentryALTinterwordspacing
C.~Zhou, Q.~Zhang, M.~Wang, L.~Guo, J.~Liang, Z.~Liu, M.~Payer, and Y.~Jiang,
  ``Minerva: browser {API} fuzzing with dynamic mod-ref analysis,'' in
  \emph{Proceedings of the 30th ACM Joint European Software Engineering
  Conference and Symposium on the Foundations of Software Engineering}, ser.
  ESEC/FSE 2022.\hskip 1em plus 0.5em minus 0.4em\relax New York, NY, USA:
  Association for Computing Machinery, 2022, pp. 1135--1147. [Online].
  Available: \url{https://doi.org/10.1145/3540250.3549107}
\BIBentrySTDinterwordspacing

\bibitem{llm_fuzzdriver_study2024}
\BIBentryALTinterwordspacing
C.~Zhang, Y.~Zheng, M.~Bai, Y.~Li, W.~Ma, X.~Xie, Y.~Li, L.~Sun, and Y.~Liu,
  ``How effective are they? exploring large language model based fuzz driver
  generation,'' in \emph{Proceedings of the 33rd ACM SIGSOFT International
  Symposium on Software Testing and Analysis}, ser. ISSTA 2024.\hskip 1em plus
  0.5em minus 0.4em\relax New York, NY, USA: Association for Computing
  Machinery, 2024, pp. 1223--1235. [Online]. Available:
  \url{https://doi.org/10.1145/3650212.3680355}
\BIBentrySTDinterwordspacing

\bibitem{deepsurf2026}
\BIBentryALTinterwordspacing
G.~C. Androutsopoulos and A.~Bianchi, ``{deepSURF}: Detecting memory safety
  vulnerabilities in {Rust} through fuzzing {LLM}-augmented harnesses,'' in
  \emph{2026 IEEE Symposium on Security and Privacy (SP)}, 2026, pp.
  3796--3815. [Online]. Available:
  \url{https://doi.org/10.1109/SP63933.2026.00060}
\BIBentrySTDinterwordspacing

\bibitem{promptfuzz}
\BIBentryALTinterwordspacing
Y.~Lyu, Y.~Xie, P.~Chen, and H.~Chen, ``Prompt fuzzing for fuzz driver
  generation,'' in \emph{Proceedings of the 2024 on ACM SIGSAC Conference on
  Computer and Communications Security}, ser. CCS '24.\hskip 1em plus 0.5em
  minus 0.4em\relax New York, NY, USA: Association for Computing Machinery,
  2024, pp. 3793--3807. [Online]. Available:
  \url{https://doi.org/10.1145/3658644.3670396}
\BIBentrySTDinterwordspacing

\bibitem{promefuzz}
\BIBentryALTinterwordspacing
Y.~Liu, J.~Deng, X.~Jia, Y.~Wang, M.~Wang, L.~Huang, T.~Wei, and P.~Su,
  ``{PromeFuzz: A Knowledge-Driven Approach to Fuzzing Harness Generation with
  Large Language Models},'' in \emph{Proceedings of the 2025 ACM SIGSAC
  Conference on Computer and Communications Security}, ser. CCS '25.\hskip 1em
  plus 0.5em minus 0.4em\relax New York, NY, USA: Association for Computing
  Machinery, 2025, pp. 1559--1573. [Online]. Available:
  \url{https://doi.org/10.1145/3719027.3765222}
\BIBentrySTDinterwordspacing

\bibitem{fuzz4all2024}
\BIBentryALTinterwordspacing
C.~S. Xia, M.~Paltenghi, J.~L. Tian, M.~Pradel, and L.~Zhang, ``{Fuzz4All}:
  Universal fuzzing with large language models,'' in \emph{Proceedings of the
  IEEE/ACM 46th International Conference on Software Engineering}, ser. ICSE
  '24.\hskip 1em plus 0.5em minus 0.4em\relax New York, NY, USA: Association
  for Computing Machinery, 2024, pp. 1--13. [Online]. Available:
  \url{https://doi.org/10.1145/3597503.3639121}
\BIBentrySTDinterwordspacing

\bibitem{gentoo2026}
\BIBentryALTinterwordspacing
V.~Vikram and R.~Padhye, ``Predicate-guided synthesis of input generators via
  {Gentoo},'' in \emph{Proceedings of the 41st IEEE/ACM International
  Conference on Automated Software Engineering}, ser. ASE '26.\hskip 1em plus
  0.5em minus 0.4em\relax New York, NY, USA: Association for Computing
  Machinery, 2026, pp. 1831--1843. [Online]. Available:
  \url{https://doi.org/10.1145/3832783.3837441}
\BIBentrySTDinterwordspacing

\bibitem{einstein2024}
\BIBentryALTinterwordspacing
B.~Johannesmeyer, A.~Slowinska, H.~Bos, and C.~Giuffrida, ``Practical
  {Data-Only} attack generation,'' in \emph{33rd USENIX Security Symposium
  (USENIX Security 24)}.\hskip 1em plus 0.5em minus 0.4em\relax Philadelphia,
  PA: USENIX Association, Aug. 2024, pp. 1401--1418. [Online]. Available:
  \url{https://www.usenix.org/conference/usenixsecurity24/presentation/johannesmeyer}
\BIBentrySTDinterwordspacing

\bibitem{retspill2023}
\BIBentryALTinterwordspacing
K.~Zeng, Z.~Lin, K.~Lu, X.~Xing, R.~Wang, A.~Doup{\'e}, Y.~Shoshitaishvili, and
  T.~Bao, ``{RetSpill}: Igniting user-controlled data to burn away {Linux}
  kernel protections,'' in \emph{Proceedings of the 2023 ACM SIGSAC Conference
  on Computer and Communications Security}, ser. CCS '23.\hskip 1em plus 0.5em
  minus 0.4em\relax New York, NY, USA: Association for Computing Machinery,
  2023, pp. 3093--3107. [Online]. Available:
  \url{https://doi.org/10.1145/3576915.3623220}
\BIBentrySTDinterwordspacing

\bibitem{mayhem}
\BIBentryALTinterwordspacing
S.~K. Cha, T.~Avgerinos, A.~Rebert, and D.~Brumley, ``Unleashing {Mayhem} on
  binary code,'' in \emph{2012 IEEE Symposium on Security and Privacy}, 2012,
  pp. 380--394. [Online]. Available: \url{https://doi.org/10.1109/SP.2012.31}
\BIBentrySTDinterwordspacing

\bibitem{revery}
\BIBentryALTinterwordspacing
Y.~Wang, C.~Zhang, X.~Xiang, Z.~Zhao, W.~Li, X.~Gong, B.~Liu, K.~Chen, and
  W.~Zou, ``{Revery: From Proof-of-Concept to Exploitable},'' in
  \emph{Proceedings of the 2018 ACM SIGSAC Conference on Computer and
  Communications Security}, ser. CCS '18.\hskip 1em plus 0.5em minus
  0.4em\relax New York, NY, USA: Association for Computing Machinery, 2018, pp.
  1914--1927. [Online]. Available:
  \url{https://doi.org/10.1145/3243734.3243847}
\BIBentrySTDinterwordspacing

\bibitem{koobe}
\BIBentryALTinterwordspacing
W.~Chen, X.~Zou, G.~Li, and Z.~Qian, ``{KOOBE}: Towards facilitating exploit
  generation of kernel {Out-Of-Bounds} write vulnerabilities,'' in \emph{29th
  USENIX Security Symposium (USENIX Security 20)}.\hskip 1em plus 0.5em minus
  0.4em\relax USENIX Association, Aug. 2020, pp. 1093--1110. [Online].
  Available:
  \url{https://www.usenix.org/conference/usenixsecurity20/presentation/chen-weiteng}
\BIBentrySTDinterwordspacing

\bibitem{fuze}
\BIBentryALTinterwordspacing
W.~Wu, Y.~Chen, J.~Xu, X.~Xing, X.~Gong, and W.~Zou, ``{FUZE}: Towards
  facilitating exploit generation for kernel {Use-After-Free}
  vulnerabilities,'' in \emph{27th USENIX Security Symposium (USENIX Security
  18)}.\hskip 1em plus 0.5em minus 0.4em\relax Baltimore, MD: USENIX
  Association, Aug. 2018, pp. 781--797. [Online]. Available:
  \url{https://www.usenix.org/conference/usenixsecurity18/presentation/wu-wei}
\BIBentrySTDinterwordspacing

\bibitem{dirtycred2022}
\BIBentryALTinterwordspacing
Z.~Lin, Y.~Wu, and X.~Xing, ``{DirtyCred}: Escalating privilege in {Linux}
  kernel,'' in \emph{Proceedings of the 2022 ACM SIGSAC Conference on Computer
  and Communications Security}, ser. CCS '22.\hskip 1em plus 0.5em minus
  0.4em\relax New York, NY, USA: Association for Computing Machinery, 2022, pp.
  1963--1976. [Online]. Available:
  \url{https://doi.org/10.1145/3548606.3560585}
\BIBentrySTDinterwordspacing

\bibitem{dirtyfree2026}
\BIBentryALTinterwordspacing
Y.~Lee, H.~Kwon, and T.~Holz, ``{DirtyFree: Simplified Data-Oriented
  Programming in the Linux Kernel},'' in \emph{Proceedings 2026 Network and
  Distributed System Security Symposium}, 2026. [Online]. Available:
  \url{https://doi.org/10.14722/ndss.2026.240527}
\BIBentrySTDinterwordspacing

\bibitem{bagua2023}
\BIBentryALTinterwordspacing
R.~Li, B.~Zhang, J.~Chen, W.~Lin, C.~Feng, and C.~Tang, ``{Towards Automatic
  and Precise Heap Layout Manipulation for General-Purpose Programs},'' in
  \emph{Proceedings 2023 Network and Distributed System Security Symposium},
  2023. [Online]. Available: \url{https://doi.org/10.14722/ndss.2023.23232}
\BIBentrySTDinterwordspacing

\bibitem{slubstick2024}
\BIBentryALTinterwordspacing
L.~Maar, S.~Gast, M.~Unterguggenberger, M.~Oberhuber, and S.~Mangard,
  ``{SLUBStick}: Arbitrary memory writes through practical software
  {Cross-Cache} attacks within the {Linux} kernel,'' in \emph{33rd USENIX
  Security Symposium (USENIX Security 24)}.\hskip 1em plus 0.5em minus
  0.4em\relax Philadelphia, PA: USENIX Association, Aug. 2024, pp. 4051--4068.
  [Online]. Available:
  \url{https://www.usenix.org/conference/usenixsecurity24/presentation/maar-slubstick}
\BIBentrySTDinterwordspacing

\bibitem{maze}
\BIBentryALTinterwordspacing
Y.~Wang, C.~Zhang, Z.~Zhao, B.~Zhang, X.~Gong, and W.~Zou, ``{MAZE}: Towards
  automated heap feng shui,'' in \emph{30th USENIX Security Symposium (USENIX
  Security 21)}.\hskip 1em plus 0.5em minus 0.4em\relax USENIX Association,
  Aug. 2021, pp. 1647--1664. [Online]. Available:
  \url{https://www.usenix.org/conference/usenixsecurity21/presentation/wang-yan}
\BIBentrySTDinterwordspacing

\bibitem{heaphopper}
\BIBentryALTinterwordspacing
M.~Eckert, A.~Bianchi, R.~Wang, Y.~Shoshitaishvili, C.~Kruegel, and G.~Vigna,
  ``{HeapHopper}: Bringing bounded model checking to heap implementation
  security,'' in \emph{27th USENIX Security Symposium (USENIX Security
  18)}.\hskip 1em plus 0.5em minus 0.4em\relax Baltimore, MD: USENIX
  Association, Aug. 2018, pp. 99--116. [Online]. Available:
  \url{https://www.usenix.org/conference/usenixsecurity18/presentation/eckert}
\BIBentrySTDinterwordspacing

\end{thebibliography}

\appendices
\section{Source Analysis and API Path Summaries}
\label{app:path_summary}
\label{subsec:implementation_analysis}

This appendix describes the source analysis supporting \autoref{subsec:design_recovery} and \autoref{subsec:design_api_effects}, followed by an example of the resulting path summaries.

\noindent\textbf{Extracting source structure.} We parse each translation unit with its compilation arguments and use Clang's JSON AST and record layouts to obtain function declarations, calls, types, and field offsets. We identify functions by their source file and name. Starting from public API entries, we follow direct calls to find allocation and release operations.

\noindent\textbf{Inferring API requirements.} We give the LLM API declarations and relevant implementation code to identify initialization, lifetime, and argument-binding requirements. We retain these inferred preconditions in $\mathrm{Req}_{a,p}$ to guide call composition and input solving as described in \autoref{subsec:design_api_effects}.

\noindent\textbf{Constructing path summaries.} A source-level symbolic interpreter processes assignments, branches, field accesses, and calls to obtain path conditions and state changes. Each path summary combines these conditions and memory operations with the LLM-inferred API requirements. When symbolic analysis cannot summarize a relevant operation, it records the unresolved operation in the summary.

\noindent\textbf{Example summary.} \autoref{tab:api_summary_source} illustrates the path summaries defined in \autoref{subsec:design_api_effects} using \texttt{at\_bitmap\_copy} from autotrace. The function creates a bitmap, copies the source pixels into it, and returns the new bitmap. Its summary records the derived values, memory requirements, operation order, and return value. The requirements on \texttt{src} guide object preparation during candidate construction, while the copy and return relations guide argument bindings for later calls.

\begin{table}[!t]
\caption{Path summary of \texttt{at\_bitmap\_copy}.}
\label{tab:api_summary_source}
\centering
\fontsize{9}{10.8}\selectfont
\setlength{\tabcolsep}{4pt}
\setlength{\heavyrulewidth}{0.5pt}
\setlength{\lightrulewidth}{0.25pt}
\renewcommand{\arraystretch}{1.05}
\begin{tabularx}{\columnwidth}{@{}>{\raggedright\arraybackslash}p{0.74in}>{\raggedright\arraybackslash}X@{}}
\toprule
\textbf{Entry} & \textbf{Recorded relation} \\
\midrule
\multicolumn{2}{@{}l@{}}{\textbf{\textit{Computing the copy size}}} \\
\texttt{width} & \texttt{src->width} \\
\texttt{height} & \texttt{src->height} \\
\texttt{planes} & \texttt{(unsigned short)src->np} \\
$N$ & $\texttt{width} \times \texttt{height} \times \texttt{planes}$ \\
\addlinespace[2pt]\midrule\addlinespace[1pt]
\multicolumn{2}{@{}l@{}}{\textbf{\textit{Memory required by the copy}}} \\
Source & $N$ readable bytes at \texttt{src->bitmap} \\
Destination & $N$ writable bytes at \texttt{dist->bitmap} \\
\addlinespace[2pt]\midrule\addlinespace[1pt]
\multicolumn{2}{@{}l@{}}{\textbf{\textit{Operations in execution order}}} \\
1. Allocate & Create \texttt{dist}. \\
2. Copy & Copy $N$ bytes from \texttt{src->bitmap}\newline
to \texttt{dist->bitmap}. \\
3. Return & \texttt{dist}, of type \texttt{at\_bitmap\_type *}. \\
\bottomrule
\end{tabularx}
\end{table}

\section{Candidate Ranking Rules}
\label{app:candidate_ranking}

This appendix gives the path selection and candidate ranking rules used in \Cref{subsec:design_sequences}.

\noindent\textbf{Path selection.}
We first deprioritize paths with recorded returns of \texttt{NULL} or \texttt{-1}.
We then prefer paths with more allocation, write, copy, fill, or target-access operations.
We construct candidates using the highest-ranked paths.
The target call's path prefix ends at the reported OOB access.

\begin{table}[!htbp]
\caption{Candidate ranking criteria.}
\label{tab:candidate_ranking}
\centering
\fontsize{9}{10.8}\selectfont
\setlength{\tabcolsep}{4pt}
\setlength{\heavyrulewidth}{0.5pt}
\setlength{\lightrulewidth}{0.25pt}
\renewcommand{\arraystretch}{1.05}
\begin{tabularx}{\columnwidth}{@{}>{\centering\arraybackslash}p{0.22in}>{\raggedright\arraybackslash}X@{}}
\toprule
\textbf{Key} & \textbf{Criterion and values} \\
\midrule
$k_1$ & \textbf{Observation.} 0: target-read result reaches caller-visible output;
1: other use of that result;
2: independent reread of the selected object;
3: unresolved. \\
\addlinespace[4pt]
$k_2$ & \textbf{Field updates.} 0: preserved; 1: none recovered;
2: a recovered relation dropped; 3: unclassified. \\
\midrule
$k_3$ & \textbf{Region type.} 0: typed object; 1: untyped byte region. \\
\addlinespace[4pt]
$k_4$ & \textbf{Allocation source.} 0: target call; 1: earlier $H_0$ call;
2:~other~plans. \\
\addlinespace[4pt]
$k_5$ & \textbf{Layout adjustment.} 0: release operations;
1: adjustable allocation without release; 2: neither. \\
\midrule
$k_6$ & Number of arguments with unresolved sources \\
\addlinespace[3pt]
$k_7$ & Number of calls added to or removed from $H_0$ \\
\addlinespace[3pt]
$k_8$ & Number of conditions requiring runtime checks \\
\addlinespace[3pt]
$k_9$ & Number of calls in the candidate \\
\bottomrule
\end{tabularx}
\end{table}

\noindent\textbf{Ranking within a group.}
Each candidate has a key $(k_1,\ldots,k_9)$ from \Cref{tab:candidate_ranking}.
We compare candidates from $k_1$ to $k_9$.
At the first differing component, the candidate with the smaller value ranks higher.
Ties are broken by the API call sequence and then the candidate identifier.

The observation key $k_1$ ranks candidate plans for execution.
An independent reread accesses the selected object again and does not by itself show a use of the target-read result.
To confirm a read-use goal, the required operations must still match events derived from that result in $\mathcal S_i$.
When a candidate has no observation plan, $k_1=0$.
For $k_2$, we compare field updates after allocation with those recovered from $H_0$.
When it has no region plan, $k_3=k_4=k_5=0$.

\noindent\textbf{Candidate selection.}
We first take the highest-ranked candidate from the first nonempty group in the applicable order:
\begin{enumerate}
\item Read requiring later observation: combined, region, observation, initial.
\item Read with a directly observable result: region, combined, observation, initial.
\item Write: region, initial, combined, observation.
\end{enumerate}

Next, we select the highest-ranked candidate from each remaining nonempty group.
For reads, this order is combined, region, observation, initial.
For writes, it is region, combined, observation, initial.
If fewer than ten candidates have been selected, we pool the unselected candidates from all groups and sort them by $(k_1,\ldots,k_9)$.
Candidates with equal keys are ordered by the read or write group order given above.
We then take candidates from the top of this list until ten have been selected or no candidates remain.

\section{Harness Construction and Input Solving}
\label{app:implementation_details}

\subsection{Candidate and Harness Construction}
\label{subsec:implementation_construction} Each API argument in the program plan has a C expression that specifies the value passed by the harness. For an API that returns a result through an output parameter, the harness passes the address of a local variable. The API writes the result to that variable, which the harness then uses in later calls. The LLM uses this plan to generate the harness, which reads integer values, byte buffers, and file paths from named JSON fields through our C runtime.

We check the generated source and AST for the planned call order, argument and result bindings, and cleanup order. After compilation, we check the seed run's API sequence using function hooks and verify that execution reaches the target source site. The ASan check passes if ASan reports no error or its first report matches the target's error type, access direction, and source location. Check failures and compiler errors guide LLM repair, as described in \autoref{subsec:design_harnesses}.

\subsection{Input Solving}
We use Z3 to solve the harness's integer inputs within their C types and declared ranges. We represent explicit C conversions in the constraints and bound arithmetic results by their C types. These inputs can also control buffer sizes and fill values. We update the JSON input with the solved values and retain the seed's byte strings and input files. Execution feedback guides further input refinement, as described in \autoref{subsec:design_measurement}.

\section{Runtime Measurement of Crash Capabilities}
\label{app:measurement}
\label{subsec:implementation_measurement}

This appendix describes the instrumentation and measurements supporting execution validation in \autoref{subsec:design_measurement}. We collect the addresses, values, and events that connect a target access to the objects it reaches and the uses of its data. Each check uses records from one execution.

\noindent\textbf{Recording executions.} We run the harness under GDB with DFSan and source hooks. ASan is disabled for this run so that its checks do not stop execution at the target access. GDB records allocations, releases, and the target access, while the hooks record values and their uses during the same run.

\noindent\textbf{Accessed bytes and objects.} The access address and width, together with the intended allocation's bounds, determine the OOB interval. We match this interval to allocation and release records to identify the objects reached and their lifetime states at the access. For typed objects, Clang's field offsets and sizes locate the affected fields. We record the exact overlap with each field to distinguish partial accesses from accesses to the entire field.

\noindent\textbf{Uses of read data.} For a scalar or pointer load, we label the OOB bytes before the target load and clear this label from source memory afterward. The loaded value keeps the label, distinguishing its later uses from independent reads of the same memory. We also label the selected region and input bytes to distinguish these data sources. Labels carried by values used in later operations identify dependencies on the target-read result and the selected region. For a memory copy, we pair the source read and destination write using their call, source location, size, and event order. These records identify uses in conditions, field stores, API returns, and copies into library or caller-accessible buffers.

\noindent\textbf{Written values.} For scalar and pointer stores, we match the destination address and width to the target access and record destination bytes before and after the store. We compare the value supplied to the store with the destination bytes after it completes. The before-and-after records also show which bytes changed. For bulk copies, we compare the source bytes with the destination bytes recorded after the copy. We report matches over the compared bytes and record whether the comparison covers the full OOB interval. Input labels identify which written values come from the supplied input.

\noindent\textbf{Output observations.} DFSan can change the heap layout and the data reached by an OOB read. We therefore also check outputs by executing the same harness and input without ASan or DFSan. GDB and source hooks remain enabled to record the target access, read data, and outputs. After confirming that this run reaches the expected target access, we compare its recorded read data with later output values and buffer contents from the same run.

Caller-accessible output can come from a copy into caller-provided storage or a buffer returned by the library. For a copy into a caller-provided buffer, we check that its source overlaps the OOB interval, its copied bytes match the read data, and its destination belongs to the caller. For a returned buffer, we can compare its contents with the target-read bytes. If a recorded copy matches those bytes, we can instead check whether its destination buffer was returned.

For buffers passed to library output functions, we compare samples of up to 64 bytes with the recorded read bytes. We align samples by address when they overlap and compare their prefixes otherwise, requiring at least 16 matching bytes.

For pointer-valued output, we compare the value passed to the output function with pointer-sized values decoded from the recorded OOB-read bytes. Allocation and release records establish whether the matching value points into a live heap object at the time of output. Each output observation retains the compared values or bytes and the extent of the comparison.

We save each run's measurements separately with its execution settings $\rho$, harness, and input for replay. These records preserve the distinction between data-flow tracking and output-content comparisons under different instrumentation.

\section{Comparison with an LLM-only Agent}
\label{app:llm_agent}

We compare \sys{} with an LLM-only agent on the same 21 cases.
The agent receives the library source, original harness, crashing input, and ASan report.
It selects API calls, generates a harness and input, and revises them using compilation and execution feedback.
We give the agent twice the recorded \sys{} assessment time for each case, with a minimum budget of 20 minutes.
Both systems use DeepSeek-V4.1-Flash-1017, with reasoning disabled for \sys{} and set to maximum for the agent.
The agent receives no \sys{} path summaries or candidate plans and does not use an SMT solver.

\begin{table}[!htbp]
\centering
\caption{Capability results and model usage.}
\label{tab:eval_llm_agent}
\fontsize{9}{10.8}\selectfont
\setlength{\tabcolsep}{3pt}
\setlength{\heavyrulewidth}{0.5pt}
\setlength{\lightrulewidth}{0.25pt}
\renewcommand{\arraystretch}{1.05}
\begin{tabularx}{\columnwidth}{@{}>{\raggedright\arraybackslash}Xrrr@{}}
\toprule
\textbf{Metric} & \textbf{\sys{}} & \textbf{LLM-only} & \textbf{Difference} \\
\midrule
Cases with capabilities & \textbf{21/21} & 14/21 & +7 cases \\
\addlinespace[1pt]\midrule\addlinespace[1pt]
Total tokens (M) & \textbf{6.57}\hphantom{0} & 60.04\hphantom{0} & $-89.1\%$ \\
Median tokens/case (M) & \textbf{0.193} & 2.634 & $-92.7\%$ \\
API cost (USD) & \textbf{0.436} & 1.246 & $-65.0\%$ \\
\bottomrule
\end{tabularx}
\par\vspace{3pt}\raggedright\footnotesize
M = million tokens (cached input, uncached input, and output).
\end{table}

\sys{} achieves higher capability coverage with lower model usage than the LLM-only agent (\Cref{tab:eval_llm_agent}).
It demonstrates at least one capability in all 21 cases, compared with 14 for the agent, while using 89.1\% fewer tokens.
Applying the same category-specific prices to both systems gives a 65.0\% reduction in model API costs.
These results support guiding API composition and input search with program analysis and constraint solving, while using the LLM to generate harnesses and seed inputs.

\end{document}